\documentclass[sigplan,10pt,nonacm]{acmart}

\usepackage{booktabs}
\usepackage{tikz}
\usetikzlibrary{arrows.meta}
\definecolor{figtrace}{RGB}{120,205,180}
\definecolor{figold}{RGB}{0,158,115}
\definecolor{figoldlight}{RGB}{214,240,232}
\definecolor{figgreen}{RGB}{0,158,115}
\definecolor{figpurple}{RGB}{204,121,167}
\definecolor{figyellow}{RGB}{240,228,66}
\definecolor{figgray}{RGB}{176,178,182}
\definecolor{figgraylight}{RGB}{237,238,240}
\definecolor{figtask}{RGB}{86,180,233}
\definecolor{figtasklight}{RGB}{225,241,251}
\definecolor{figagent}{RGB}{170,68,153}
\definecolor{figagentlight}{RGB}{243,229,241}
\definecolor{fignew}{RGB}{242,127,174}
\definecolor{fignewlight}{RGB}{253,226,236}
\definecolor{mgpt}{RGB}{0,0,0}
\definecolor{mqwen}{RGB}{8,45,255}
\definecolor{mtongyi}{RGB}{255,96,3}
\definecolor{figink}{RGB}{30,34,40}
\definecolor{figmuted}{RGB}{110,115,123}
\providecommand{\logodir}{figures/logos}
\newcommand{\logo}[2]{\includegraphics[height=#2]{\logodir/#1.pdf}}
\newcommand{\model}[2]{\raisebox{-0.25ex}{\logo{#1}{1.9ex}}\hspace{0.35em}#2}
\newcommand{\cachekey}{{\scriptsize\textcolor{figold}{\rule{0.9em}{0.9ex}}\,\textcolor{figmuted}{old tool responses}}}
\tikzset{
  fig/.style={x=1cm,y=1cm,font=\footnotesize,text=figink},
  tok/.style={anchor=west,inner sep=0pt,minimum height=0.40cm,text height=1.35ex,text depth=0.3ex,rounded corners=1.2pt,fill=figgraylight},
  tool/.style={tok,fill=figoldlight},
  gone/.style={tok,fill=none,draw=figgray,line width=0.4pt,dash pattern=on 1.6pt off 1.4pt,text=figgray},
  head/.style={anchor=west,inner sep=0pt,font=\footnotesize\scshape},
  note/.style={inner sep=0pt,font=\scriptsize,text=figmuted},
  hair/.style={figgray,line width=0.4pt},
  flow/.style={-{Stealth[length=1.5mm,width=1.3mm]},figink!85,line width=0.5pt,rounded corners=1.5pt},
}

\newcommand{\robot}{%
    \draw (0,0.50) -- (0,0.57);\fill (0,0.59) circle (0.032);
    \fill[rounded corners=0.6pt] (-0.30,0.25) rectangle (-0.20,0.38) (0.20,0.25) rectangle (0.30,0.38);
    \filldraw[fill=white,rounded corners=2.2pt] (-0.22,0.13) rectangle (0.22,0.49);
    \fill (-0.085,0.33) circle (0.036) (0.085,0.33) circle (0.036);
    \draw (-0.08,0.235) arc[start angle=200,end angle=340,radius=0.085];
    \draw (0,0.13) -- (0,0.07);
    \fill[rounded corners=0.6pt] (-0.14,-0.48) rectangle (-0.045,-0.30) (0.045,-0.48) rectangle (0.14,-0.30);
    \draw (-0.20,-0.02) -- (-0.36,-0.21);\fill (-0.36,-0.21) circle (0.038);
    \draw (0.20,-0.02) -- (0.36,-0.21);\fill (0.36,-0.21) circle (0.038);
    \filldraw[fill=white,rounded corners=2.2pt] (-0.20,-0.33) rectangle (0.20,0.07);
    \draw (0,-0.13) circle (0.05);
}
\newcommand{\figcard}[5]{%
  \fill[figgray!38,rounded corners=2pt] (#1+0.03,#2-0.03) rectangle ++(#3,#4);
  \fill[white,rounded corners=2pt] (#1,#2) rectangle ++(#3,#4);
  \begin{scope}\clip[rounded corners=2pt] (#1,#2) rectangle ++(#3,#4);
    \fill[#5light!55] (#1,#2) rectangle ++(#3,#4);\fill[#5!26] (#1,#2+#4-0.26) rectangle ++(#3,0.26);\end{scope}
  \draw[#5!75,line width=0.4pt,rounded corners=2pt] (#1,#2) rectangle ++(#3,#4);}
\newcommand{\figplain}[4]{%
  \fill[figgray!38,rounded corners=2pt] (#1+0.03,#2-0.03) rectangle ++(#3,#4);
  \filldraw[fill=white,draw=figgray!70,line width=0.4pt,rounded corners=2pt] (#1,#2) rectangle ++(#3,#4);}
\newcommand{\figusericon}[3]{\fill[#3] (#1,#2+0.048) circle (0.043);
  \fill[#3] (#1-0.085,#2-0.085) arc[start angle=180,end angle=0,x radius=0.085,y radius=0.085] -- cycle;}
\newcommand{\figboticon}[3]{\fill[#3,rounded corners=0.8pt] (#1-0.09,#2-0.08) rectangle (#1+0.09,#2+0.045);
  \fill[white] (#1-0.037,#2-0.015) circle (0.021) (#1+0.037,#2-0.015) circle (0.021);
  \draw[#3,line width=0.5pt] (#1,#2+0.045) -- (#1,#2+0.085);\fill[#3] (#1,#2+0.092) circle (0.019);}
\newcommand{\figtermicon}[3]{\draw[#3,line width=0.45pt,rounded corners=0.8pt] (#1-0.10,#2-0.072) rectangle (#1+0.10,#2+0.072);
  \draw[#3,line width=0.45pt,line cap=round,line join=round] (#1-0.058,#2+0.032) -- (#1-0.022,#2) -- (#1-0.058,#2-0.032);
  \draw[#3,line width=0.45pt,line cap=round] (#1+0.005,#2-0.034) -- (#1+0.058,#2-0.034);}
\newcommand{\figboard}[4]{%
  \foreach \i in {0,...,#4} {\fill[figgray] (#1+0.065+\i*0.14,#3-0.165) rectangle ++(0.05,0.05);}
  \filldraw[fill=white,draw=figgray,line width=0.4pt,rounded corners=1.2pt] (#1,#3-0.12) rectangle (#2,#3+0.12);}
\newcommand{\figblocks}[4]{\foreach \i in {1,...,#3} {\fill[#4,rounded corners=0.5pt] (#1-0.14+\i*0.14,#2-0.075) rectangle ++(0.115,0.15);}}

\usepackage{longtable}

\newcommand{\cP}{\mathcal{P}}
\newcommand{\cS}{\mathcal{S}}
\newcommand{\cO}{\mathcal{O}}
\newcommand{\cN}{\mathcal{N}}
\newcommand{\cH}{\mathcal{H}}
\newcommand{\cT}{\mathcal{T}}
\newcommand{\cK}{\mathcal{K}}
\newcommand{\Dtext}{\Delta_{\text{text}}}
\newcommand{\Dcache}{\Delta_{\text{cache}}}
\newcommand{\Dresponses}{\Delta_{\text{resp.}}}
\newcommand{\NoHistory}{\textsc{No-History}}
\newcommand{\Recompute}{\textsc{Recompute}}
\newcommand{\Retain}{\textsc{Retain}}
\newcommand{\Full}{\textsc{Full}}
\newcommand{\Prefill}{\textsc{Prefill}}

\begin{document}

\title{Same Text, Different Cache: Characterizing KV Cache Interventions in LLM Agents}

\author{Arya Raeesi}
\affiliation{%
  \institution{Norwegian University of Science and Technology}
  \city{Trondheim}
  \country{Norway}}
\email{aryar@stud.ntnu.no}

\author{Isak Olav Sjøberg}
\affiliation{%
  \institution{Norwegian University of Science and Technology}
  \city{Trondheim}
  \country{Norway}}
\email{isakos@stud.ntnu.no}

\author{Einar Nævdal}
\authornote{Currently with the European Space Agency (ESA), European Space Research and Technology Centre (ESTEC). This work was conducted independently and does not represent the views of ESA.}
\affiliation{%
  \institution{Independent Researcher}
  \city{Noordwijk}
  \country{Netherlands}}
\email{einar.naevdal@gmail.com}

\begin{abstract}
\emergencystretch=2em
The context of a large language model (LLM) agent grows with every tool response. A serving system can free memory by removing the responses the agent has acted on from the key--value (KV) cache. The cache entries of the agent's own messages stay, and they still depend on what was removed. We introduce a method that replays single LLM calls with different cache contents and measures how the agent's next action changes, and apply it to three open-weight LLMs on a coding and a search benchmark. Removing up to 81.4\% of the context from the cache changes the agent's next action at least 83.7\% less than removing all earlier messages and responses. When the cache is later evicted, recomputing it from only the remaining context gives the first token up to 12.7 times sooner than recomputing it from the full context. Compared with the full recomputation, the cheaper one changes the agent's next action at least 84.9\% less than removing all earlier messages and responses. These results suggest that a serving system can remove these tool responses from the cache, keep the agent's messages, and recompute an evicted cache from the remaining context. We propose the method as a protocol that future work on cache management for LLM agents can use to free GPU memory safely.
\end{abstract}


\maketitle

\section{Introduction}
\label{sec:intro}

The context of an LLM agent grows with every tool response, and tool responses can come to fill most of it~\cite{lindenbauer2025complexity, xiao2025agentdiet, liu2026latent}. The agent has already acted on all but the newest. Their KV cache still occupies GPU memory, even while the agent waits for a tool~\cite{xia2026mori}. A serving system can free this memory by removing the responses the agent has acted on from the cache and keeping the rest~\cite{fu2026cache}.

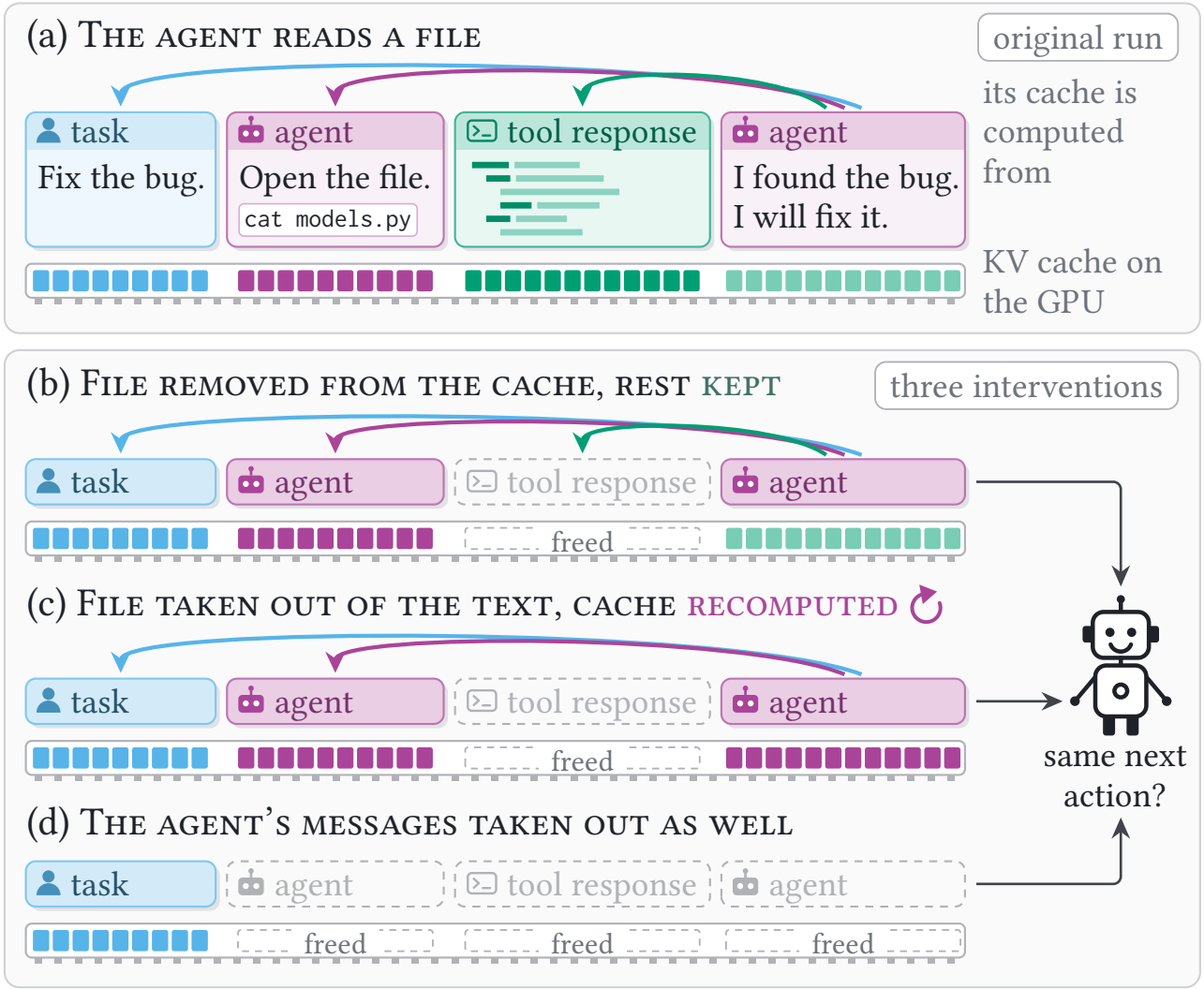
\begin{figure}[t]
  \centering
\begin{tikzpicture}[fig,
    panel/.style={fill=figgraylight!30,draw=figgray!60,line width=0.4pt,rounded corners=3pt},
    even/.style={text height=1.35ex,text depth=0.3ex},
    say/.style={anchor=north west,align=left,inner sep=0pt,font=\scriptsize},
    role/.style={note,even,anchor=west},
    see/.style={line width=0.8pt,-{Stealth[length=1.5mm,width=1.4mm]}},
    tag/.style={note,even,anchor=east,inner xsep=3pt,inner ysep=1.2pt,fill=white,draw=figgray,line width=0.35pt,rounded corners=2.2pt}]
  \newcommand{\card}[4]{\figcard{#1}{#2}{#3}{0.95}{#4}}
  \newcommand{\ghost}[3]{\draw[figgray,line width=0.4pt,rounded corners=2pt,dash pattern=on 1.6pt off 1.4pt] (#1,#2) rectangle ++(#3,0.95);}
  \newcommand{\code}[4]{%
    \fill[#3] (#1+0.10,#2+0.555) rectangle ++(0.26,0.045) (#1+0.20,#2+0.460) rectangle ++(0.17,0.045)
      (#1+0.30,#2+0.270) rectangle ++(0.22,0.045) (#1+0.20,#2+0.175) rectangle ++(0.17,0.045);
    \fill[#4] (#1+0.40,#2+0.555) rectangle ++(0.46,0.045) (#1+0.41,#2+0.460) rectangle ++(0.62,0.045)
      (#1+0.30,#2+0.365) rectangle ++(0.84,0.045) (#1+0.56,#2+0.270) rectangle ++(0.44,0.045)
      (#1+0.41,#2+0.175) rectangle ++(0.36,0.045) (#1+0.30,#2+0.080) rectangle ++(0.58,0.045);}
  \newcommand{\blocks}[4]{\figblocks{#1+0.045}{#2-0.24}{#3}{#4}}
  \newcommand{\board}[1]{\figboard{0.15}{6.78}{#1-0.24}{46}}
  \newcommand{\freedat}[3]{\draw[figgray,line width=0.35pt,rounded corners=0.6pt,dash pattern=on 1.4pt off 1.2pt] (#1,#3-0.315) rectangle ++(#2,0.15);
    \node[inner sep=0pt,font=\tiny,text=figmuted,fill=white,text height=1.2ex,text depth=0pt,minimum width=0.62cm] at (#1+#2/2,#3-0.242) {freed};}
  \newcommand{\freed}[1]{\freedat{3.252}{1.655}{#1}}
  \newcommand{\chip}[4]{%
    \fill[figgray!38,rounded corners=2pt] (#1+0.03,#2-0.03) rectangle ++(#3,0.32);
    \filldraw[fill=#4!26,draw=#4!75,line width=0.4pt,rounded corners=2pt] (#1,#2) rectangle ++(#3,0.32);}
  \newcommand{\nochip}[3]{\draw[figgray,line width=0.4pt,rounded corners=2pt,dash pattern=on 1.6pt off 1.4pt] (#1,#2) rectangle ++(#3,0.32);}
  \newcommand{\variant}[3]{%
    \board{#1}
    \chip{0.15}{#1}{1.34}{figtask}\figusericon{0.31}{#1+0.165}{figtask!80!black}
    \node[role,text=figtask!45!black] at (0.46,#1+0.16) {task};
    \blocks{0.155}{#1}{9}{figtask}
    \nochip{3.18}{#1}{1.80}\figtermicon{3.37}{#1+0.165}{figgray}
    \node[role,text=figgray] at (3.54,#1+0.16) {tool response};
    \freed{#1}
    \ifnum#2=1
      \chip{1.57}{#1}{1.53}{figagent}\figboticon{1.74}{#1+0.16}{figagent}
      \node[role,text=figagent!70!black] at (1.90,#1+0.16) {agent};
      \blocks{1.603}{#1}{10}{figagent}
      \chip{5.06}{#1}{1.72}{figagent}\figboticon{5.23}{#1+0.16}{figagent}
      \node[role,text=figagent!70!black] at (5.39,#1+0.16) {agent};
      \draw[see,figtask] (6.05,#1+0.35) .. controls +(-0.9,0.34) and +(0,0.34) .. (0.82,#1+0.36);
      \draw[see,figagent] (5.93,#1+0.35) .. controls +(-0.7,0.29) and +(0,0.29) .. (2.335,#1+0.36);
      \ifnum#3=1 \draw[see,figold] (5.80,#1+0.35) .. controls +(-0.35,0.25) and +(0,0.25) .. (4.08,#1+0.36);\blocks{5.048}{#1}{12}{figtrace}
      \else\blocks{5.048}{#1}{12}{figagent}\fi
    \else
      \nochip{1.57}{#1}{1.53}\figboticon{1.74}{#1+0.16}{figgray}
      \node[role,text=figgray] at (1.90,#1+0.16) {agent};
      \freedat{1.648}{1.375}{#1}
      \nochip{5.06}{#1}{1.72}\figboticon{5.23}{#1+0.16}{figgray}
      \node[role,text=figgray] at (5.39,#1+0.16) {agent};
      \freedat{5.093}{1.655}{#1}
    \fi}
  \newcommand{\messages}[3]{%
    \board{#1}
    \card{0.15}{#1}{1.34}{figtask}\figusericon{0.31}{#1+0.82}{figtask!80!black}
    \node[role,text=figtask!45!black] at (0.46,#1+0.815) {task};
    \node[say] at (0.23,#1+0.59) {Fix the bug.};
    \blocks{0.155}{#1}{9}{figtask}
    \card{1.57}{#1}{1.53}{figagent}\figboticon{1.74}{#1+0.815}{figagent}
    \node[role,text=figagent!70!black] at (1.90,#1+0.815) {agent};
    \node[say] at (1.65,#1+0.59) {Open the file.};
    \node[anchor=south west,inner sep=1.1pt,font=\tiny\ttfamily,fill=white,draw=figagent!45,line width=0.3pt,rounded corners=1pt] at (1.65,#1+0.07) {\resizebox{1.18cm}{!}{cat models.py}};
    \blocks{1.603}{#1}{10}{figagent}
    \ifnum#2=1
      \card{3.18}{#1}{1.80}{figold}\figtermicon{3.37}{#1+0.82}{figold!85!black}
      \node[role,text=figold!60!black] at (3.54,#1+0.815) {tool response};
      \code{3.20}{#1}{figold!90!black}{figold!45}
      \blocks{3.207}{#1}{12}{figold}
    \else
      \ghost{3.18}{#1}{1.80}\figtermicon{3.37}{#1+0.82}{figgray}
      \node[role,text=figgray] at (3.54,#1+0.815) {tool response};
      \code{3.20}{#1}{figgray!75}{figgray!40}
      \freed{#1}
    \fi
    \card{5.06}{#1}{1.72}{figagent}\figboticon{5.23}{#1+0.815}{figagent}
    \node[role,text=figagent!70!black] at (5.39,#1+0.815) {agent};
    \node[say] at (5.14,#1+0.59) {I found the bug.\\I will fix it.};
    \draw[see,figtask] (6.05,#1+0.98) .. controls +(-0.9,0.38) and +(0,0.38) .. (0.82,#1+0.99);
    \draw[see,figagent] (5.93,#1+0.98) .. controls +(-0.7,0.33) and +(0,0.33) .. (2.335,#1+0.99);
    \ifnum#3=1 \draw[see,figold] (5.80,#1+0.98) .. controls +(-0.35,0.29) and +(0,0.29) .. (4.08,#1+0.99);\blocks{5.048}{#1}{12}{figtrace}
    \else\blocks{5.048}{#1}{12}{figagent}\fi}
  \draw[panel] (0,4.62) rectangle (8.44,6.95);
  \draw[panel] (0,0) rectangle (8.44,4.50);
  \node[head] at (0.15,6.71) {{\normalfont (a)} The agent reads a file};
  \node[tag] at (8.29,6.71) {original run};
  \node[note,anchor=west,align=left] at (6.90,6.05) {its cache is\\computed\\from};
  \messages{5.23}{1}{1}
  \node[note,anchor=west,align=left] at (6.90,4.99) {KV cache on\\the GPU};
  \node[head] at (0.15,4.25) {{\normalfont (b)} File removed from the cache, rest \textcolor{figtrace!55!black}{kept}};
  \node[tag] at (8.29,4.25) {three interventions};
  \variant{3.41}{1}{1}
  \node[head] (hc) at (0.15,2.70) {{\normalfont (c)} File taken out of the text, cache \textcolor{figagent}{recomputed}};
  \begin{scope}[shift={(hc.east)},xshift=1.9mm,yshift=-0.2mm,figagent]
    \draw[line width=0.75pt,line cap=round] (20:0.10) arc[start angle=20,end angle=-258,radius=0.10];
    \fill[shift={(100:0.10)},rotate=10] (0.095,0) -- (-0.02,0.07) -- (-0.02,-0.07) -- cycle;
  \end{scope}
  \variant{1.86}{1}{0}
  \node[head] at (0.15,1.15) {{\normalfont (d)} The agent's messages taken out as well};
  \variant{0.57}{0}{0}
  \draw[flow] (6.86,3.57) -| (7.88,2.83);
  \draw[flow] (6.86,2.02) -- (7.47,2.02);
  \draw[flow] (6.86,0.73) -| (7.88,1.20);
  \begin{scope}[shift={(7.88,2.21)},scale=0.9,figink,line width=0.85pt,line cap=round]\robot\end{scope}
  \node[note,text=figink,align=center] at (7.84,1.49) {same next\\action?};
\end{tikzpicture}
  \caption{The question of this paper. In (b) and (c), the agent sees the same messages. Only the cache of its last message differs, which is light green if it was computed with the file in view, and purple if not. Row (d) also removes its messages.}
  \Description{Two boxes. The top box, marked as the original run, shows row a: four messages as cards with an icon and a role. In blue, the task is to fix the bug. In purple, the agent opens the file with a command. In green, a tool response is shown as lines of code. In purple, the agent writes that it found the bug and will fix it. Below the cards, a row of blocks shows the KV cache on the GPU, with the blocks of each message under its card. Arrows lead from the last message to the three messages its cache is computed from, and its blocks are light green. The bottom box, marked as three interventions, shows rows b, c and d with the same four messages as small labels above the same row of blocks. In row b, the file is removed from the cache and the rest is kept: the label of the tool response is dashed, its blocks are empty and marked as freed, a green arrow still leads to it, and the blocks of the last message are still light green. In row c, the file is taken out of the text and the cache is recomputed: the blocks of the tool response are also freed, no arrow leads to it, and the blocks of the last message are purple. In row d, the messages of the agent are taken out as well: only the task and its blocks remain, and all other blocks are freed. An arrow leads from each of the three rows to the agent, drawn as a robot, with the question whether it takes the same next action.}
  \label{fig:problem}
\end{figure}

What stays may still carry information from what was removed, because the cache entries of the agent's own messages were computed with these responses in view~\cite{fu2026cache}. In Figure~\ref{fig:problem}, an agent reads a file and then writes that it will fix a bug in it. If the file is removed from the cache, the message keeps the cache entries that were computed with the file in view (b). If the file is instead taken out of the text, as some agent frameworks do~\cite{lindenbauer2025complexity}, the cache of the message is computed again without it (c). If the agent's own messages are removed as well, the information they carry in their text is also lost (d). In (b) and (c), the text is the same, and only the cache differs.

This difference matters when a server runs out of memory and evicts the whole cache of a waiting agent. Before the agent can continue, its cache has to be computed again. The server can recompute it from the full original context, including the removed responses~\cite{fu2026cache}, which gives the cache in Figure~\ref{fig:problem}b. It can also recompute it from only the remaining context, which is cheaper and gives the cache in Figure~\ref{fig:problem}c. The cheaper option is safe only if the agent's next action depends little on the information that is lost.

Earlier studies test whether this information matters by comparing accuracy over whole tasks~\cite{kontonis2026memento, shao2026context, devoto2026letting}. This comparison shows whether the outcome of a task changed, and not which of the agent's actions did. We measure this change and make two contributions\footnote{Code: \href{https://github.com/raeesiarya/KVInterventions}{\nolinkurl{github.com/raeesiarya/KVInterventions}}}. The first is a method that replays individual LLM calls under four interventions on the cache and measures how the agent's next action changes. The second is a characterization of three open-weight LLMs on SWE-bench Verified~\cite{jimenez2024swebench} and BrowseComp-Plus~\cite{chen2025browsecomp}, a coding and a search benchmark. It asks how much the removal changes the next action, whether the cache that stays carries what was removed, and whether recomputing from the remaining context can replace recomputing from the full context. We do not evaluate task success, and a changed action is not necessarily a worse one.
\section{Related Work}
\label{sec:related}

\textbf{(i) Caches of waiting agents.} Several systems decide where to keep the KV cache of an agent while a tool runs~\cite{li2025continuum, xia2026mori, kang2026evolving}, or schedule whole agent programs instead of separate requests~\cite{kang2026thunderagent, abuzakuk2026orbit}. We ask how the agent's next action changes when such a system evicts a cache from which tool responses were removed. \textbf{(ii) Removing context.} Agent frameworks shorten the text of the context~\cite{lindenbauer2025complexity, rafique2026clawvm}, whereas other methods remove entries from the KV cache and keep the rest~\cite{wang2026actkv, liu2026agentkv, feng2026stepkv, fu2026cache}. These works decide what to remove. We take the removal as given, perform it with AKV~\cite{fu2026cache}, and measure how it changes the agent's next action. \textbf{(iii) Information in the cache.} Models write conclusions about earlier tokens into the cache of later ones~\cite{li2026notes}, and such entries can be repaired or erased after an edit~\cite{yu2026budgeted, li2026kveraser}. We test whether these entries change what an agent does once the earlier tokens are removed from the cache. \textbf{(iv) Reused and recomputed caches.} Recomputing the cache without the original context lowers task accuracy in one study~\cite{kontonis2026memento} and makes no measurable difference in others~\cite{shao2026context, devoto2026letting}. The closest studies compare reused and fresh caches when one agent reads the cache of another~\cite{singh2026forgetful, liang2026reuse, geng2026relaycaching}. We consider an agent that continues from its own cache. We also measure what the text of its own messages contributes, which these studies hold fixed.

\section{Method}
\label{sec:method}

We consider agents that consist of a model that calls tools in a loop. For each task, we record the trajectory of the agent, meaning the full sequence of model calls and tool responses. We then repeat individual model calls, which we call steps, while changing only the contents of the cache, and compare the next actions of the agent.

\subsection{Four Conditions}
\label{sec:conditions}

\begin{figure*}[t]
  \centering
\begin{tikzpicture}[fig,
    panel/.style={fill=figgraylight!30,draw=figgray!60,line width=0.4pt,rounded corners=3pt},
    card/.style={fill=white,draw=figgray!70,line width=0.4pt,rounded corners=2pt},
    even/.style={text height=1.35ex,text depth=0.3ex},
    say/.style={anchor=north west,align=left,inner sep=0pt,font=\scriptsize},
    role/.style={note,even,anchor=west}]
  \draw[panel] (0,4.29) rectangle (17.6,8.08);
  \draw[panel] (0,-0.48) rectangle (17.6,4.15);
  \node[head] at (0.20,7.82) {What the agent has in its context at step $t$};
  \node[head] at (0.20,3.91) {The same step under four conditions, 16 samples each};
  \newcommand{\condcard}[1]{\figplain{#1}{0.24}{4.15}{3.44}}
  \condcard{0.20}\condcard{4.55}\condcard{8.90}\condcard{13.25}
  \input{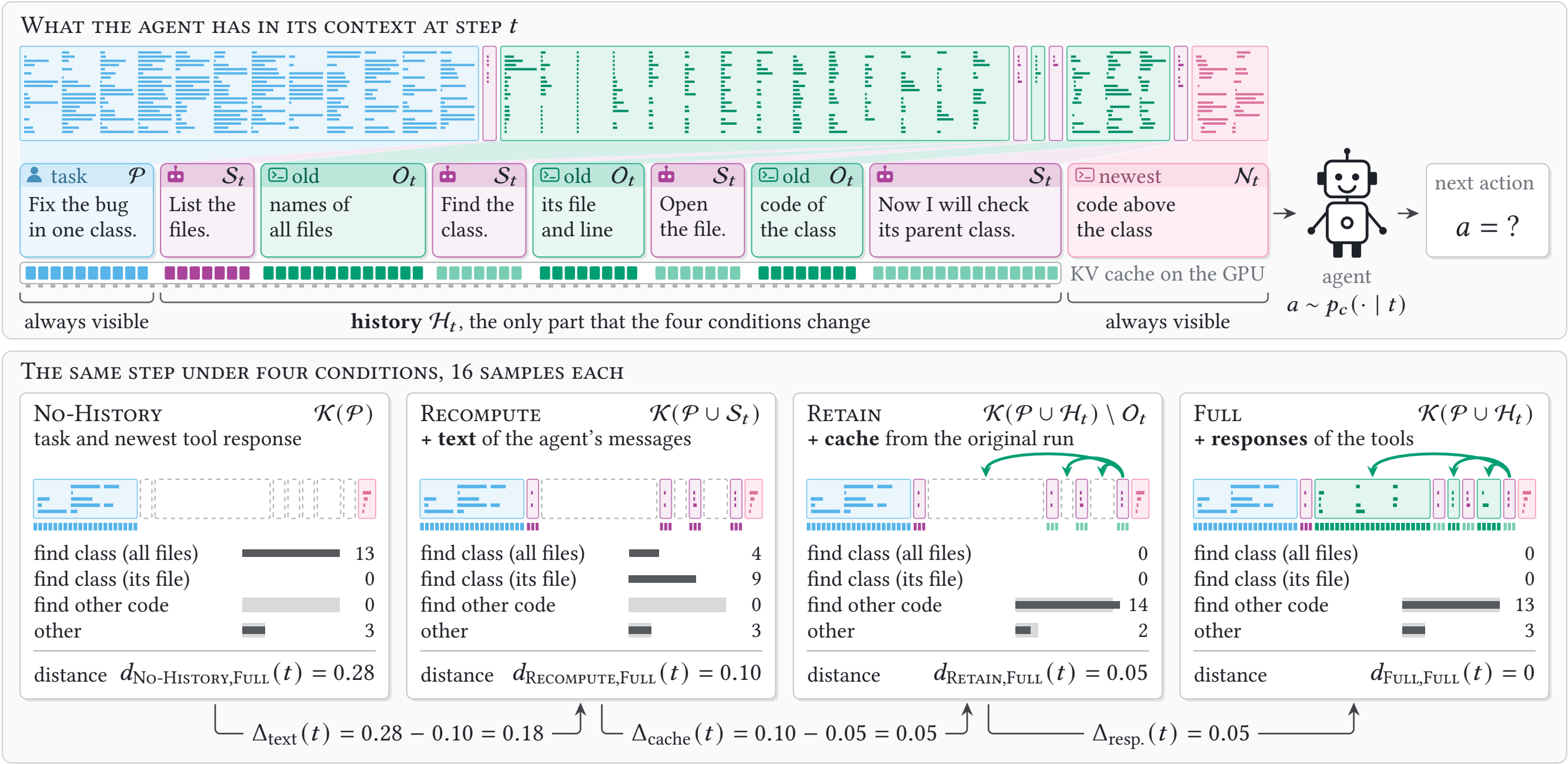}
  \newcommand{\turn}[6]{
    \figcard{#1}{5.21}{#2}{1.05}{#3}
    \node[role,text=#3!60!black] at (#1+0.34,6.125) {#4};
    \node[say] at (#1+0.09,5.90) {#5};
    \node[note,even,anchor=east,text=figink] at (#1+#2-0.07,6.125) {#6};}
  \figboard{0.20}{11.91}{5.03}{82}
  \turn{0.20}{1.50}{figtask}{task}{Fix the bug\\in one class.}{$\cP$}\figusericon{0.36}{6.135}{figtask!80!black}
  \figblocks{0.2625}{5.03}{10}{figtask}
  \turn{1.78}{1.05}{figagent}{}{List the\\files.}{$\cS_t$}\figboticon{1.95}{6.13}{figagent}
  \figblocks{1.8275}{5.03}{7}{figagent}
  \turn{2.91}{1.85}{figold}{old}{names of\\all files}{$\cO_t$}\figtermicon{3.10}{6.135}{figold!85!black}
  \figblocks{2.9375}{5.03}{13}{figold}
  \turn{4.84}{1.05}{figagent}{}{Find the\\class.}{$\cS_t$}\figboticon{5.01}{6.13}{figagent}
  \figblocks{4.8875}{5.03}{7}{figtrace}
  \turn{5.97}{1.25}{figold}{old}{its file\\and line}{$\cO_t$}\figtermicon{6.16}{6.135}{figold!85!black}
  \figblocks{6.0475}{5.03}{8}{figold}
  \turn{7.30}{1.05}{figagent}{}{Open\\the file.}{$\cS_t$}\figboticon{7.47}{6.13}{figagent}
  \figblocks{7.3475}{5.03}{7}{figtrace}
  \turn{8.43}{1.25}{figold}{old}{code of\\the class}{$\cO_t$}\figtermicon{8.62}{6.135}{figold!85!black}
  \figblocks{8.5075}{5.03}{8}{figold}
  \turn{9.76}{2.15}{figagent}{}{Now I will check\\its parent class.}{$\cS_t$}\figboticon{9.93}{6.13}{figagent}
  \figblocks{9.7975}{5.03}{15}{figtrace}
  \turn{11.99}{2.25}{fignew}{newest}{code above\\the class}{$\cN_t$}\figtermicon{12.18}{6.135}{fignew!80!black}
  \node[note,anchor=west] at (12.01,5.03) {KV cache on the GPU};
  \newcommand{\spanlabel}[3]{
    \draw[figink!70,line width=0.5pt,rounded corners=1.5pt] (#1,4.81) -- (#1,4.70) -- (#2,4.70) -- (#2,4.81);
    \node[note,even,text=figink] at ({(#1+#2)/2},4.49) {#3};}
  \spanlabel{0.20}{1.70}{always visible}
  \spanlabel{1.78}{11.91}{\textbf{history} $\cH_t$, the only part that the four conditions change}
  \spanlabel{11.99}{14.24}{always visible}
  \begin{scope}[shift={(15.13,5.74)},scale=1.12,figink,line width=0.9pt,line cap=round]
    \robot
  \end{scope}
  \node[note,even] at (15.13,5.00) {agent};
  \node[note,even,text=figink] at (15.13,4.68) {$a \sim p_c(\cdot \mid t)$};
  \draw[flow] (14.30,5.70) -- (14.56,5.70);
  \draw[flow] (15.70,5.70) -- (15.94,5.70);
  \figplain{16.02}{5.21}{1.38}{1.05}
  \node[role] at (16.11,6.05) {next action};
  \node[font=\normalsize] at (16.71,5.56) {$a = {?}$};
  \newcommand{\actionrow}[5]{
    \node[note,even,anchor=west,text=figink] at (#1+0.15,#2) {#3};
    \ifnum#5>0 \fill[figgray!50] (#1+2.50,#2-0.08) rectangle ++(#5*0.084,0.16);\fi
    \ifnum#4>0 \fill[figink!75] (#1+2.50,#2-0.04) rectangle ++(#4*0.084,0.08);\fi
    \node[note,anchor=east,text=figink] at (#1+4.00,#2) {#4};}
  \newcommand{\condition}[6]{
    \node[anchor=west,inner sep=0pt] at (#1+0.15,3.45) {#2};
    \node[note,even,anchor=east,text=figink] at (#1+4.00,3.45) {$#5$};
    \node[note,even,anchor=west,text=figink] at (#1+0.15,3.17) {#3};
    #6
    \draw[hair] (#1+0.15,0.78) -- ++(3.85,0);
    \node[note,anchor=west,text=figink] at (#1+0.15,0.52) {distance};
    \node[anchor=east,inner sep=0pt] at (#1+4.00,0.52) {$d_{#2,\Full}(t) = #4$};}
  \newcommand{\counts}[5]{\actionrow{#1}{1.88}{find class (all files)}{#2}{0}\actionrow{#1}{1.59}{find class (its file)}{#3}{0}%
    \actionrow{#1}{1.30}{find other code}{#4}{13}\actionrow{#1}{1.01}{other}{#5}{3}}
    \condition{0.20}{\NoHistory}{task and newest tool response}{0.28}{\cK(\cP)}{\counts{0.20}{13}{0}{0}{3}}
  \condition{4.55}{\Recompute}{\textbf{+ text} of the agent's messages}{0.10}{\cK(\cP \cup \cS_t)}{\counts{4.55}{4}{9}{0}{3}}
  \condition{8.90}{\Retain}{\textbf{+ cache} from the original run}{0.05}{\cK(\cP \cup \cH_t) \setminus \cO_t}{\counts{8.90}{0}{0}{14}{2}}
  \condition{13.25}{\Full}{\textbf{+ responses} of the tools}{0}{\cK(\cP \cup \cH_t)}{\counts{13.25}{0}{0}{13}{3}}
  \foreach \x/\part/\value in {2.275/\Dtext/{0.28 - 0.10 = 0.18},6.625/\Dcache/{0.10 - 0.05 = 0.05},10.975/\Dresponses/{0.05}} {
    \draw[flow] (\x+0.12,0.18) |- (\x+2.2,-0.15) -| (\x+4.23,0.20);
    \node[even,inner sep=2.5pt,fill=figgraylight!30] at (\x+2.175,-0.15) {$\part(t) = \value$};}
\end{tikzpicture}
  \caption{An example step. \textbf{Top:} the agent has found the class with the bug and wants to check its parent class. Its next action $a$ is sampled from $p_c(\cdot \mid t)$, the probabilities of all possible actions at step $t$ under condition $c$. \textbf{Bottom:} we sample 16 actions under each condition. Dark bars are the counts under each condition, and the light bars behind them are the counts under \Full{}. Under \Recompute{}, 13 of the 16 actions search again for code that the agent has already found. Under \Retain{}, 14 move on to other code, and under \Full{}, 13 do. Messages with a dashed outline are hidden from the model in that condition. The blocks below each message are its cache. Light green means that it was computed while old tool responses were visible, as the green arrows show.}
  \Description{Top: the context of the agent at one step. Nine messages are drawn as pages of miniature text, each above a card with an icon, a symbol and a summary. In blue, the task is to fix the bug in one class. In purple, the agent lists the files, finds the class, opens its file, and writes that it will now check the parent class. In green, three old tool responses give the names of all files, the file and line of the class, and its code. In pink, the newest tool response shows the code above the class. A row of blocks below the cards shows the KV cache on the GPU. The blocks of the first message of the agent are purple, and those of its later messages are light green. Brackets mark the task and the newest tool response as always visible, and the messages between them as the history, the only part that the four conditions change. The agent, drawn as a robot, then samples its next action. Bottom: four cards, one per condition. Each shows the nine messages in miniature with their cache, the counts of four groups of actions among 16 samples as bars, and the distance from Full. Hidden messages have a dashed outline and no cache. No-History shows only the task and the newest tool response. Recompute adds the text of the messages of the agent, and their cache is purple. Retain adds the cache from the original run: the cache of the later messages is light green, and green arrows lead from the last message of the agent to the hidden old tool responses. Full adds the old tool responses. The groups of actions are to find the class in all files, to find it in its file, to find other code, and other. No-History: 13, 0, 0, 3, distance 0.28. Recompute: 4, 9, 0, 3, distance 0.10. Retain: 0, 0, 14, 2, distance 0.05. Full: 0, 0, 13, 3, distance 0. Arrows between neighboring cards give the three parts: text 0.28 minus 0.10 is 0.18, cache 0.10 minus 0.05 is 0.05, and responses 0.05.}
  \label{fig:conditions}
\end{figure*}

Earlier steps can affect the next action of an agent through the text of its own messages, through the cache of these messages, and through the old tool responses. To separate these contributions, we repeat each step under four conditions: \NoHistory{}, \Recompute{}, \Retain{}, and \Full{}. \NoHistory{} withholds all three, and each of the others adds one. To define them formally, we first introduce the parts of the context and what it means to drop tokens.

\paragraph{Context of a step.}
At step $t$, the agent has written the messages $M_1, \dots, M_{t-1}$, including their reasoning and tool calls. Let $R_i$ be all tool responses to $M_i$. The agent's own messages, the old tool responses, and the newest tool response are then
\begin{equation}
  \cS_t = \bigcup_{i=1}^{t-1} M_i , \qquad
  \cO_t = \bigcup_{i=1}^{t-2} R_i , \qquad
  \cN_t = R_{t-1} .
  \label{eq:context}
\end{equation}
Together with the instructions and the task $\cP$, they form the context of $n_t$ tokens (Figure~\ref{fig:conditions}, top). Both $\cP$ and $\cN_t$ are visible in every condition. The conditions change only the history $\cH_t = \cS_t \cup \cO_t$ between them.

\paragraph{Dropping tokens.}
Let $\cK(X)$ be the cache after processing the tokens $X$ in order, each at its position in the full context. It has one entry per token, which consists of the keys and values of that token in all layers. We say that the tokens $Y \subset X$ are dropped when their entries are removed and all other entries stay unchanged, and write the result as $\cK(X) \setminus Y$. If other tokens follow $Y$, this differs from computing the cache without $Y$,
\begin{equation}
  \cK(X) \setminus Y \neq \cK(X \setminus Y) ,
  \label{eq:drop}
\end{equation}
because the entries of the later tokens were computed while $Y$ was visible and still depend on it.

\paragraph{Cache under each condition.}
With the notation above, we define each condition by its cache before the model processes the newest tool response $\cN_t$,
\begin{subequations}
\label{eq:conditions}
\begin{align}
  \NoHistory{}    &: \cK(\cP) \label{eq:no-history} \\
  \Recompute{} &: \cK(\cP \cup \cS_t) \label{eq:recompute} \\
  \Retain{}   &: \cK(\cP \cup \cH_t) \setminus \cO_t \label{eq:retain} \\
  \Full{}   &: \cK(\cP \cup \cH_t) . \label{eq:full}
\end{align}
\end{subequations}
\Retain{} drops the old tool responses $\cO_t$ from the cache of \Full{}, whereas \Recompute{} computes the cache without them. In both, the agent sees the same tokens at the same positions. They differ only in whether $\cO_t$ was visible when the cache of the agent's own messages $\cS_t$ was computed.

\subsection{Distance Between Actions}
\label{sec:distance}

\paragraph{Actions.}
At step $t$, the model generates its reasoning, followed by a tool call or a final answer, which we call the action $a$ of the step. The model can choose different actions for the same input. We therefore sample $B = 16$ actions $a_c^{1}, \dots, a_c^{B}$ at each step under each condition $c$, which makes it unlikely that we miss an action that the model often chooses.

\paragraph{Similarity of two actions.}
Two actions can do nearly the same without being identical, such as two commands that read overlapping parts of a file. We therefore compare their words. Let $W(a)$ be the set of distinct words in the arguments of a tool call or in the text of a final answer, where words from a tool call and words from a final answer count as different. The similarity of two actions is the share of their words that occur in both, which is the Jaccard index~\cite{bouchard2013jaccard},
\begin{equation}
  s(a, a') = \frac{|W(a) \cap W(a')|}{|W(a) \cup W(a')|} .
  \label{eq:words}
\end{equation}

\paragraph{Distance between two conditions.}
The mean similarity between the actions under conditions $c$ and $c'$ is
\begin{equation}
  m_{c,c'}(t) = \frac{1}{B(B-1)} \sum_{\substack{i,j=1 \\ i \neq j}}^{B} s\bigl( a_c^{i}, a_{c'}^{j} \bigr) .  \label{eq:similarity}
\end{equation}
Following~\cite{gretton2012kernel}, we define the distance between the two conditions as
\begin{equation}
  d_{c,c'}(t) = \frac{1}{2} \bigl( m_{c,c}(t) + m_{c',c'}(t) \bigr) - m_{c,c'}(t) .
  \label{eq:distance}
\end{equation}
The first two terms account for the variation from sampling within each condition. The distance is at most 1, and close to 0 if both conditions lead to the same actions equally often. As a reference for how large a distance is, we use $d_{\NoHistory,\Full}(t)$, where the agent has lost its whole history.

\subsection{Three Parts of the History}
\label{sec:parts}

We define the contribution of the text, the cache, and the old tool responses as the decrease in distance from \Full{} when each is added,
\begin{subequations}
\label{eq:parts}
\begin{align}
  \Dtext(t)      &= d_{\NoHistory,\Full}(t) - d_{\Recompute,\Full}(t) \label{eq:text} \\
  \Dcache(t)     &= d_{\Recompute,\Full}(t) - d_{\Retain,\Full}(t) \label{eq:cache} \\
  \Dresponses(t) &= d_{\Retain,\Full}(t) . \label{eq:responses}
\end{align}
\end{subequations}
The three parts add up to $d_{\NoHistory,\Full}(t)$. Each part depends on what was added before it, and a different order could give different values. We report the means over the set $\cT$ of measured steps with at least one old tool response. Appendix~\ref{app:quantities} defines all reported quantities.

\subsection{Restoring an Evicted Cache}
\label{sec:restore}

\paragraph{Two ways to restore.}
We say that a cache is evicted when all of its entries are removed, for example to free memory while the agent waits for a tool. The cache then has to be computed again before the agent can continue. If old tool responses $\cO_t$ had been dropped from it, the server can restore it in two ways. An exact restore processes the whole context before the newest tool response $\cN_t$ and drops $\cO_t$ again, which gives the cache of \Retain{} (Equation~\ref{eq:retain}). A cheaper alternative is a prefill, which processes only the visible tokens and skips $\cO_t$. It gives the cache
\begin{equation}
  \Prefill{} : \tilde{\cK}(\cP \cup \cS_t) ,
  \label{eq:prefill}
\end{equation}
where $\tilde{\cK}(X)$ is the cache after processing the tokens $X$ in order, numbered consecutively instead of by their positions in the full context. \Prefill{} differs from \Recompute{} only in these positions. We keep \Recompute{} as a control, because it has the same positions as \Retain{} and therefore differs from it only in the cache.

\paragraph{Restore error.}
We define the restore error as the distance between \Prefill{} and \Retain{} (Equation~\ref{eq:distance}), averaged over the measured steps $\cT$,
\begin{equation}
  \varepsilon = \frac{1}{|\cT|} \sum_{t \in \cT} d_{\Prefill,\Retain}(t) .
  \label{eq:restore}
\end{equation}
An error close to 0 means that the server can use the prefill with little effect on the next action.

\section{Results}
\label{sec:results}

\subsection{Experimental Setup}
\label{sec:setup}

\paragraph{Models.}
We use three open-weight models that reason before they act: gpt-oss-20b (henceforth gpt-oss)\footnote{Model: \href{https://huggingface.co/openai/gpt-oss-20b}{\nolinkurl{huggingface.co/openai/gpt-oss-20b}}}~\cite{openai2025gptoss}, Qwen3-30B-A3B-Thinking-2507 (henceforth Qwen3)\footnote{Model: \href{https://huggingface.co/Qwen/Qwen3-30B-A3B-Thinking-2507}{\nolinkurl{huggingface.co/Qwen/Qwen3-30B-A3B-Thinking-2507}}}~\cite{yang2025qwen3}, and Tongyi-DeepResearch-30B-A3B (henceforth Tongyi)\footnote{Model: \href{https://huggingface.co/Alibaba-NLP/Tongyi-DeepResearch-30B-A3B}{\nolinkurl{huggingface.co/Alibaba-NLP/Tongyi-DeepResearch-30B-A3B}}}~\cite{tongyi2025deepresearch}.

gpt-oss has 21B parameters and 24 layers, and is trained to browse the web, run Python code, and call functions defined by a developer~\cite{openai2025gptoss}. Two architectural properties concern the cache. First, every second layer attends only to the latest 128 tokens, and only the other 12 layers can read older messages. Second, its position embeddings are rescaled from an original context of 4,096 tokens to 131,072~\cite{openai2025gptoss}. Dropping old tool responses leaves gaps between the positions of the visible tokens, and the rescaling may affect how the model handles them.

Qwen3 and Tongyi use a different architecture, with 30.5B parameters and 48 layers~\cite{yang2025qwen3}. All of these layers attend to the whole context, and the position embeddings are not rescaled. The two models differ in what they were trained to do. Qwen3 is a general model for mathematics, science, coding, and tool use. Tongyi starts from the base model of Qwen3-30B-A3B and is trained to answer questions by searching the web. Its training includes contexts of up to 128K tokens and examples in which a summary replaces the older tool responses~\cite{tongyi2025deepresearch}. Tongyi has therefore been trained to act without these responses, which the reports on the other two models do not describe.

\paragraph{Benchmarks.}
We choose one benchmark for coding and one for search. Tongyi is trained for search, whereas Qwen3 has the same architecture without this training. Comparing the two lets us ask whether the training changes how much the next action depends on the cache. gpt-oss is trained both to run code and to browse the web, and lets us test whether we see the same results in a model with a different architecture.

SWE-bench Verified\footnote{Benchmark: \href{https://github.com/SWE-bench/SWE-bench}{\nolinkurl{github.com/SWE-bench/SWE-bench}}}~\cite{jimenez2024swebench, openai2024verified} contains 500 issues from Python repositories on GitHub. The model works in a shell, and the tool responses are mostly code and the output of commands. A response can become outdated when the model edits the file that it shows. BrowseComp-Plus\footnote{Benchmark: \href{https://github.com/texttron/BrowseComp-Plus}{\nolinkurl{github.com/texttron/BrowseComp-Plus}}}~\cite{chen2025browsecomp} contains 830 questions over a fixed corpus of about 100,000 documents. The model searches this corpus, and the tool responses are passages from the documents. Since the corpus is fixed, these passages stay valid throughout the task. Appendix~\ref{app:setup} describes the agents.

\paragraph{Tasks and steps.}
Each model attempts the same 25 random tasks from each benchmark, and we record one trajectory (all model calls and tool responses) per task. The first steps (single model calls) have no old tool responses $\cO_t$ (those before the newest one). We leave them out, because \Retain{} and \Full{} are then the same, and measure up to 10 random steps from the rest of each trajectory. Without this limit, the tasks with the longest trajectories would have the most weight in the means. Table~\ref{tab:workloads} reports the number of measured steps and the share of their context that consists of old tool responses,
\begin{equation}
  \pi = \frac{\sum_{t \in \cT} |\cO_t|}{\sum_{t \in \cT} n_t} .
  \label{eq:share}
\end{equation}

\begin{table}[t]
  \centering
  \small
  \setlength{\tabcolsep}{4pt}
    \caption{The measured steps. Context is the median context length in tokens, and $\pi$ is the share of all tokens that lies in old tool responses (Equation~\ref{eq:share}).}
    \label{tab:workloads}
  \begin{tabular*}{\columnwidth}{@{\extracolsep{\fill}}llcccc@{}}
    \toprule
    Benchmark & Model & Tasks & Steps & Context & $\pi$ \\
    \midrule
    SWE-bench Verified & gpt-oss & 25 & 246 & 11,429 & 58.9\% \\
     & Qwen3 & 25 & 134 & 8,643 & 12.0\% \\
     & Tongyi & 25 & 237 & 13,418 & 34.8\% \\
    \midrule
    BrowseComp-Plus & gpt-oss & 25 & 247 & 48,008 & 81.4\% \\
     & Qwen3 & 25 & 5 & 10,886 & 28.5\% \\
     & Tongyi & 25 & 158 & 23,359 & 68.1\% \\
    \bottomrule
  \end{tabular*}
\end{table}

On BrowseComp-Plus, Qwen3 usually answers after at most one round of searches. This leaves only 5 steps, and we draw no conclusions from them.

\paragraph{Recording and replay.}
We record the trajectories with vLLM~\cite{kwon2023vllm}, which serves the agents unmodified and returns the exact tokens of every model call. We replay these tokens in AKV~\cite{fu2026cache}, a system built on SGLang~\cite{zheng2024sglang} that can drop chosen tokens from the KV cache of an agent and keep the rest unchanged, as \Retain{} requires. All conditions, including \Full{}, are replayed in AKV, and their comparison therefore does not depend on the system used for recording. Appendix~\ref{app:setup} gives all settings.

\subsection{How Much Does a Drop Change the Next Action?}
\label{sec:drop}

We first ask what a drop costs. \Retain{} drops all old tool responses and keeps the rest of the cache, and we measure its distance from \Full{}. For scale, we use the distance of \NoHistory{}, where the agent has lost its whole history (Section~\ref{sec:distance}). Figure~\ref{fig:drop} gives both.

\begin{figure}[t]
  \centering
  \input{figures/results/drop}
  \caption{Distance from \Full{} (Equation~\ref{eq:distance}) under \NoHistory{} (open marker) and under \Retain{} (filled marker). Each large marker is the mean over all measured steps, and each small dot is the mean over the steps of one trajectory (Equation~\ref{eq:mean}). Bands are 95\% confidence intervals (Equation~\ref{eq:interval}). The right columns give the share of the distance of \NoHistory{} that \Retain{} recovers, and the share of the text part $\Dtext$ (Equation~\ref{eq:shares}). $^\ast$\, Qwen3 on BrowseComp-Plus has 5 measured steps.}
  \Description{Two panels, one per benchmark, with three rows each, one per model. Every model has a logo, a color and a marker shape: gpt-oss is black with circles, Qwen3 is blue with squares, and Tongyi is orange with diamonds. The horizontal axis is the distance from Full, from 0 to 0.60, with a vertical line at zero for Full. Each row has a filled marker for Retain close to zero and an open marker for No-History far from it, each with a band for its confidence interval and small dots for the single trajectories. Two columns to the right give the share of the distance of No-History that Retain recovers, and the share of the text part. The values of No-History and Retain, with the recovered share and the share of the text part: SWE-bench Verified: gpt-oss 0.241 and 0.028 (88.5 and 71.5 percent), Qwen3 0.343 and 0.015 (95.5 and 95.0 percent), Tongyi 0.288 and 0.031 (89.1 and 85.7 percent). BrowseComp-Plus: gpt-oss 0.126 and 0.013 (89.3 and 73.1 percent), Qwen3 0.346 and 0.001 (99.6 and 99.3 percent), Tongyi 0.269 and 0.044 (83.7 and 78.7 percent). The row of Qwen3 on BrowseComp-Plus is gray and marked with an asterisk, because it has 5 measured steps.}
  \label{fig:drop}
\end{figure}

\textbf{\emph{Dropping the old tool responses changes the next action little.}}
For gpt-oss on BrowseComp-Plus, although a drop removes 81.4\% of the context (Table~\ref{tab:workloads}), \Retain{} recovers 89.3\% of the distance of \NoHistory{}. The same pattern appears on SWE-bench Verified and for the other models, whose architecture differs from that of gpt-oss, as described in Section~\ref{sec:setup}. The recovered share is lowest for Tongyi on BrowseComp-Plus, with 83.7\%. For models of similar size and architecture, a server can therefore expect to free the cache of the old tool responses at a small cost to the agent's next action. Most of this cost comes from the few latest tool responses, as the ablation in Appendix~\ref{sec:depth} shows. Appendix~\ref{app:cost} reports how much memory a drop frees.

\textbf{\emph{Most of this recovery comes from the text of the agent's own messages.}}
For gpt-oss on BrowseComp-Plus, the 89.3\% that \Retain{} recovers consists of 73.1\% from the text part $\Dtext$ and 16.2\% from the cache part $\Dcache$ (Equation~\ref{eq:parts}). Section~\ref{sec:skip} examines the cache part. The text part is at least 71.5\% for every model and benchmark. These parts are consistent with an agent that writes into its messages what it takes from a response, since the messages include its reasoning and its tool calls. In short, this indicates that the agent's own messages are the part of the history that a server has to keep for models similar to the three we measure.

\subsection{Does the Retained Cache Carry What Was Dropped?}
\label{sec:skip}
\begin{figure}[t]
  \centering
\begin{tikzpicture}[fig,panel/.style={fill=figgraylight!30,draw=figgray!60,line width=0.4pt,rounded corners=3pt}]
  \draw[panel] (0,2.360) rectangle (8.44,4.020);
  \node[head] at (0.15,3.800) {{\normalfont (a)} SWE-bench Verified};
  \draw[figink!80,line width=0.6pt] (2.972,2.440) -- (2.972,3.620);
  \draw[figgray!55,line width=0.3pt] (4.056,2.440) -- (4.056,3.620);
  \draw[figgray!55,line width=0.3pt] (5.139,2.440) -- (5.139,3.620);
  \draw[panel] (0,0.600) rectangle (8.44,2.260);
  \node[head] at (0.15,2.040) {{\normalfont (b)} BrowseComp-Plus};
  \draw[figink!80,line width=0.6pt] (2.972,0.680) -- (2.972,1.860);
  \draw[figgray!55,line width=0.3pt] (4.056,0.680) -- (4.056,1.860);
  \draw[figgray!55,line width=0.3pt] (5.139,0.680) -- (5.139,1.860);
  \node[inner sep=0pt] at (0.40,3.420) {\logo{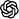}{0.27cm}};
  \node[anchor=west,inner sep=0pt,text=figink] at (0.64,3.420) {gpt-oss};
  \node[inner sep=0pt] at (0.40,3.020) {\logo{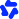}{0.27cm}};
  \node[anchor=west,inner sep=0pt,text=figink] at (0.64,3.020) {Qwen3};
  \node[inner sep=0pt] at (0.40,2.620) {\logo{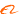}{0.27cm}};
  \node[anchor=west,inner sep=0pt,text=figink] at (0.64,2.620) {Tongyi};
  \node[inner sep=0pt] at (0.40,1.660) {\logo{openai}{0.27cm}};
  \node[anchor=west,inner sep=0pt,text=figink] at (0.64,1.660) {gpt-oss};
  \node[inner sep=0pt] at (0.40,1.260) {\logo{qwen}{0.27cm}};
  \node[anchor=west,inner sep=0pt,text=figgray!70!figink] at (0.64,1.260) {Qwen3};
  \node[inner sep=0pt] at (0.40,0.860) {\logo{alibaba}{0.27cm}};
  \node[anchor=west,inner sep=0pt,text=figink] at (0.64,0.860) {Tongyi};
  \node[note,anchor=north] at (2.972,0.530) {0};
  \node[note,anchor=north] at (4.056,0.530) {0.03};
  \node[note,anchor=north] at (5.139,0.530) {0.06};
  \node[note,anchor=south] at (3.875,0.02) {cache part $\Dcache$};
  \fill[figgray!38] (2.898,3.250) rectangle (3.032,3.590);
  \draw[mgpt,line width=0.9pt] (3.895,3.510) -- (5.185,3.510);
  \filldraw[draw=mgpt,fill=white,line width=0.6pt] (4.457,3.510) circle (0.063);
  \node[inner sep=0pt,text=figink] at (6.050,3.420) {0.041};
  \draw[mgpt,line width=0.9pt] (3.067,3.330) -- (3.445,3.330);
  \filldraw[draw=mgpt,fill=mgpt,line width=0.6pt] (3.252,3.330) circle (0.063);
  \node[inner sep=0pt,text=figink] at (7.600,3.420) {0.008};
  \fill[figgray!38] (2.903,2.850) rectangle (3.036,3.190);
  \draw[mqwen,line width=0.9pt] (2.803,3.110) -- (3.254,3.110);
  \filldraw[draw=mqwen,fill=white,line width=0.6pt] (2.978,3.054) rectangle (3.091,3.166);
  \node[inner sep=0pt,text=figink] at (6.050,3.020) {0.002};
  \draw[mqwen,line width=0.9pt] (2.605,2.930) -- (3.113,2.930);
  \filldraw[draw=mqwen,fill=mqwen,line width=0.6pt] (2.838,2.874) rectangle (2.950,2.986);
  \node[inner sep=0pt,text=figink] at (7.600,3.020) {$-$0.002};
  \fill[figgray!38] (2.965,2.450) rectangle (3.087,2.790);
  \draw[mtongyi,line width=0.9pt] (2.883,2.710) -- (3.861,2.710);
  \filldraw[draw=mtongyi,fill=white,line width=0.6pt] (3.327,2.792) -- (3.396,2.710) -- (3.327,2.628) -- (3.257,2.710) -- cycle;
  \node[inner sep=0pt,text=figink] at (6.050,2.620) {0.010};
  \draw[mtongyi,line width=0.9pt] (2.926,2.530) -- (4.359,2.530);
  \filldraw[draw=mtongyi,fill=mtongyi,line width=0.6pt] (3.546,2.612) -- (3.616,2.530) -- (3.546,2.448) -- (3.477,2.530) -- cycle;
  \node[inner sep=0pt,text=figink] at (7.600,2.620) {0.016};
  \fill[figgray!38] (2.914,1.490) rectangle (3.095,1.830);
  \draw[mgpt,line width=0.9pt] (3.433,1.750) -- (4.028,1.750);
  \filldraw[draw=mgpt,fill=white,line width=0.6pt] (3.711,1.750) circle (0.063);
  \node[inner sep=0pt,text=figink] at (6.050,1.660) {0.020};
  \draw[mgpt,line width=0.9pt] (2.881,1.570) -- (3.330,1.570);
  \filldraw[draw=mgpt,fill=mgpt,line width=0.6pt] (3.106,1.570) circle (0.063);
  \node[inner sep=0pt,text=figink] at (7.600,1.660) {0.004};
  \fill[figgray!38] (2.403,1.090) rectangle (3.613,1.430);
  \draw[figgray,line width=0.9pt] (2.755,1.350) -- (3.389,1.350);
  \filldraw[draw=figgray,fill=white,line width=0.6pt] (2.953,1.294) rectangle (3.065,1.406);
  \node[inner sep=0pt,text=figgray!70!figink] at (6.050,1.260) {0.001\rlap{$^\ast$}};
  \draw[figgray,line width=0.9pt] (3.063,1.170) -- (3.363,1.170);
  \filldraw[draw=figgray,fill=figgray,line width=0.6pt] (3.156,1.114) rectangle (3.269,1.226);
  \node[inner sep=0pt,text=figgray!70!figink] at (7.600,1.260) {0.007\rlap{$^\ast$}};
  \fill[figgray!38] (2.924,0.690) rectangle (3.140,1.030);
  \draw[mtongyi,line width=0.9pt] (3.033,0.950) -- (4.009,0.950);
  \filldraw[draw=mtongyi,fill=white,line width=0.6pt] (3.463,1.032) -- (3.533,0.950) -- (3.463,0.868) -- (3.394,0.950) -- cycle;
  \node[inner sep=0pt,text=figink] at (6.050,0.860) {0.014};
  \draw[mtongyi,line width=0.9pt] (3.509,0.770) -- (5.061,0.770);
  \filldraw[draw=mtongyi,fill=mtongyi,line width=0.6pt] (4.212,0.852) -- (4.282,0.770) -- (4.212,0.688) -- (4.142,0.770) -- cycle;
  \node[inner sep=0pt,text=figink] at (7.600,0.860) {0.034};
  \draw[-{Stealth[length=1.3mm,width=1.1mm]},figmuted,line width=0.5pt] (2.892,4.220) -- (2.552,4.220);
  \node[note,anchor=east] at (2.512,4.220) {recomputing closer};
  \draw[-{Stealth[length=1.3mm,width=1.1mm]},figmuted,line width=0.5pt] (3.052,4.220) -- (3.392,4.220);
  \node[note,anchor=west] at (3.432,4.220) {\Retain{} closer};
  \filldraw[draw=figink,fill=white,line width=0.6pt] (5.370,4.220) circle (0.063);
  \node[note,anchor=west] at (5.470,4.220) {\Recompute{}};
  \filldraw[draw=figink,fill=figink,line width=0.6pt] (6.920,4.220) circle (0.063);
  \node[note,anchor=west] at (7.020,4.220) {\Prefill{}};
\end{tikzpicture}%
 \caption{The cache part $\Dcache$ (Equation~\ref{eq:cache}) with \Recompute{} (open marker) and with \Prefill{} in its place (filled marker). Each marker is the mean over all measured steps (Equation~\ref{eq:mean}), and each line is its 95\% confidence interval (Equation~\ref{eq:interval}). To the right of zero, \Retain{} is closer to \Full{} than the recomputed cache. The gray band is the confidence interval of the distance between two samples of \Full{} (Equation~\ref{eq:identity}). The right columns give both values. $^\ast$\,Qwen3 on BrowseComp-Plus has 5 measured steps.}
  \Description{Two panels, one per benchmark, with three rows each, one per model, in the colors and marker shapes of the models. The horizontal axis is the cache part, with ticks at 0, 0.03 and 0.06 and a vertical line at zero. To the right of zero, Retain is closer to Full, and to the left, the recomputed cache is. Each row has an open marker for Recompute and a filled marker for Prefill, each with a horizontal line for its confidence interval, and a gray band around zero for the distance between two samples of Full. No interval lies entirely below zero. Two columns to the right give both values. The values with their intervals, first for Recompute and then for Prefill: SWE-bench Verified: gpt-oss 0.041 from 0.026 to 0.061 and 0.008 from 0.003 to 0.013, Qwen3 0.002 from -0.005 to 0.008 and -0.002 from -0.010 to 0.004, Tongyi 0.010 from -0.002 to 0.025 and 0.016 from -0.001 to 0.038. BrowseComp-Plus: gpt-oss 0.020 from 0.013 to 0.029 and 0.004 from -0.003 to 0.010, Qwen3 0.001 from -0.006 to 0.012 and 0.007 from 0.003 to 0.011, Tongyi 0.014 from 0.002 to 0.029 and 0.034 from 0.015 to 0.058. The row of Qwen3 on BrowseComp-Plus is gray and marked with an asterisk, because it has 5 measured steps.}
  \label{fig:skip}
\end{figure}

The previous experiment leaves the cache part $\Dcache$, and we next ask what it consists of. Figure~\ref{fig:skip} compares \Retain{} with a cache recomputed at the original positions (\Recompute{}) and at consecutive positions (\Prefill{}, see Section~\ref{sec:restore}).

\textbf{\emph{What the agent has not written down is lost with the drop.}}
We test the case of Figure~\ref{fig:problem} directly, meaning that an old tool response contains a code and the agent's own message says only that it will submit this code. The newest tool response then asks for it. After the drop, the code is no longer visible, and only the cache of the agent's message was computed with it in view. Under \Full{}, all three models submit the right code in at least 99\% of 400 outputs. Under \Retain{}, none of the 400 outputs contains it (Appendix~\ref{app:setup}). The retained cache of a message thus does not let the agent reproduce a detail that the message leaves out. The same holds in the steps from the benchmarks, as Appendix~\ref{sec:details} shows.

\textbf{\emph{The positions of the tokens can change the next action more than the content of the cache.}}
For gpt-oss on BrowseComp-Plus, the cache part $\Dcache$ is 0.020 with \Recompute{}, which is the 16.2\% of the previous experiment, and 0.004 with \Prefill{}. The two differ only in the positions of the tokens (Section~\ref{sec:restore}). \Recompute{} leaves gaps where the dropped responses were, and most of the cache part disappears once the gaps do. The same appears on SWE-bench Verified. We suspect that the rescaled position embeddings of gpt-oss (Section~\ref{sec:setup}) cause this; however, we have not tested it. Tongyi on BrowseComp-Plus shows the opposite, and its cache part rises from 0.014 to 0.034. Qwen3 shows neither effect, and its cache part is 0.002 with \Recompute{} and $-$0.002 with \Prefill{} on SWE-bench Verified. As stated in Section~\ref{sec:setup}, Qwen3 on BrowseComp-Plus has only 5 measured steps, and we therefore draw no conclusions from them. Together, these results show that a server that recomputes a cache has to choose the positions of the remaining tokens for each model.

\subsection{Can a Prefill Replace an Exact Restore?}
\label{sec:prefill}

This experiment turns from a drop to an eviction, after which the server restores the cache exactly or with a prefill, as defined in Section~\ref{sec:restore}. Table~\ref{tab:restore} gives the time to first token (TTFT) of both restores and the restore error $\varepsilon$.

\begin{table}[t]
  \centering
  \small
  \setlength{\tabcolsep}{2pt}
  \caption{Restoring an evicted cache exactly (open marker) or with a prefill (filled marker). The first columns give the TTFT as the median over the timed steps (Equation~\ref{eq:time}), which Appendix~\ref{app:setup} specifies, and the factor between the two (Equation~\ref{eq:factor}). The last columns give the restore error $\varepsilon$ (Equation~\ref{eq:restore}) with its 95\% confidence interval (Equation~\ref{eq:interval}), and as a share of the distance of \NoHistory{}. $\downarrow$ marks columns where a lower value is better. $^\ast$\,Qwen3 on BrowseComp-Plus has 5 measured steps. Its restore error is negative because the estimate of a distance (Equation~\ref{eq:distance}) can fall below 0.}
  \label{tab:restore}
\begin{tabular*}{\columnwidth}{@{\extracolsep{\fill}}llrr@{\hskip2pt{\color{figgray}\vrule width 0.3pt}\hskip2pt}lr@{}}
  \toprule
   & \multicolumn{3}{c}{TTFT (s)\,$\downarrow$} & \multicolumn{2}{c}{Restore error $\varepsilon$\,$\downarrow$} \\
  \cmidrule(lr){2-4}\cmidrule{5-6}
  Model & \tikz[baseline=-0.6ex]{\path (0,-0.10) rectangle (1.62,0.10);\node[note,inner sep=0pt] at (0.464,0) {1\,s};\node[note,inner sep=0pt] at (1.353,0) {10\,s};} & exact & \multicolumn{1}{r}{prefill} & distance & share \\
  \midrule
  \multicolumn{6}{@{}l}{\emph{SWE-bench Verified}} \\
  \model{openai}{gpt-oss} & \tikz[baseline=-0.6ex]{\path (0,-0.10) rectangle (1.62,0.10);\draw[figgray!55,line width=0.3pt] (0.464,-0.13) -- (0.464,0.13);\draw[figgray!55,line width=0.3pt] (1.353,-0.13) -- (1.353,0.13);\draw[-{Stealth[length=1.3mm,width=1.2mm]},mgpt,line width=0.8pt] (0.664,0) -- (0.346,0);\filldraw[draw=mgpt,fill=white,line width=0.6pt] (0.734,0.000) circle (0.063);\filldraw[draw=mgpt,fill=mgpt,line width=0.6pt] (0.256,0.000) circle (0.063);\node[note,anchor=west,text=figink] at (0.844,0) {3.5$\times$};} & 2.01 & 0.58 & 0.017\,{\scriptsize[0.013, 0.023]} & 7.2\% \\
  \model{qwen}{Qwen3} & \tikz[baseline=-0.6ex]{\path (0,-0.10) rectangle (1.62,0.10);\draw[figgray!55,line width=0.3pt] (0.464,-0.13) -- (0.464,0.13);\draw[figgray!55,line width=0.3pt] (1.353,-0.13) -- (1.353,0.13);\draw[mqwen,line width=0.8pt] (0.245,0) -- (0.186,0);\filldraw[draw=mqwen,fill=white,line width=0.6pt] (0.189,-0.056) rectangle (0.301,0.056);\filldraw[draw=mqwen,fill=mqwen,line width=0.6pt] (0.130,-0.056) rectangle (0.242,0.056);\node[note,anchor=west,text=figink] at (0.355,0) {1.2$\times$};} & 0.57 & 0.49 & 0.007\,{\scriptsize[0.002, 0.013]} & 2.0\% \\
  \model{alibaba}{Tongyi} & \tikz[baseline=-0.6ex]{\path (0,-0.10) rectangle (1.62,0.10);\draw[figgray!55,line width=0.3pt] (0.464,-0.13) -- (0.464,0.13);\draw[figgray!55,line width=0.3pt] (1.353,-0.13) -- (1.353,0.13);\draw[mtongyi,line width=0.8pt] (0.841,0) -- (0.634,0);\filldraw[draw=mtongyi,fill=white,line width=0.6pt] (0.841,0.082) -- (0.911,0.000) -- (0.841,-0.082) -- (0.771,0.000) -- cycle;\filldraw[draw=mtongyi,fill=mtongyi,line width=0.6pt] (0.634,0.082) -- (0.704,0.000) -- (0.634,-0.082) -- (0.565,0.000) -- cycle;\node[note,anchor=west,text=figink] at (0.951,0) {1.7$\times$};} & 2.65 & 1.55 & 0.018\,{\scriptsize[0.008, 0.031]} & 6.2\% \\
  \addlinespace[2pt]
  \multicolumn{6}{@{}l}{\emph{BrowseComp-Plus}} \\
  \model{openai}{gpt-oss} & \tikz[baseline=-0.6ex]{\path (0,-0.10) rectangle (1.62,0.10);\draw[figgray!55,line width=0.3pt] (0.464,-0.13) -- (0.464,0.13);\draw[figgray!55,line width=0.3pt] (1.353,-0.13) -- (1.353,0.13);\draw[-{Stealth[length=1.3mm,width=1.2mm]},mgpt,line width=0.8pt] (1.414,0) -- (0.595,0);\filldraw[draw=mgpt,fill=white,line width=0.6pt] (1.484,0.000) circle (0.063);\filldraw[draw=mgpt,fill=mgpt,line width=0.6pt] (0.505,0.000) circle (0.063);\node[note,fill=white,inner sep=1pt,text=figink] at (0.995,0) {12.7$\times$};} & 14.06 & 1.11 & 0.014\,{\scriptsize[0.010, 0.018]} & 10.9\% \\
  \model{qwen}{Qwen3} & \tikz[baseline=-0.6ex]{\path (0,-0.10) rectangle (1.62,0.10);\draw[figgray!55,line width=0.3pt] (0.464,-0.13) -- (0.464,0.13);\draw[figgray!55,line width=0.3pt] (1.353,-0.13) -- (1.353,0.13);\draw[figgray,line width=0.8pt] (0.323,0) -- (0.161,0);\filldraw[draw=figgray,fill=white,line width=0.6pt] (0.266,-0.056) rectangle (0.379,0.056);\filldraw[draw=figgray,fill=figgray,line width=0.6pt] (0.105,-0.056) rectangle (0.218,0.056);\node[note,anchor=west,text=figink] at (0.433,0) {1.5$\times$};} & 0.69 & 0.46 & $-$0.008\,{\scriptsize[$-$0.013, $-$0.003]} & $-$2.3\%\rlap{\,$^\ast$} \\
  \model{alibaba}{Tongyi} & \tikz[baseline=-0.6ex]{\path (0,-0.10) rectangle (1.62,0.10);\draw[figgray!55,line width=0.3pt] (0.464,-0.13) -- (0.464,0.13);\draw[figgray!55,line width=0.3pt] (1.353,-0.13) -- (1.353,0.13);\draw[-{Stealth[length=1.3mm,width=1.2mm]},mtongyi,line width=0.8pt] (0.657,0) -- (0.214,0);\filldraw[draw=mtongyi,fill=white,line width=0.6pt] (0.727,0.082) -- (0.797,0.000) -- (0.727,-0.082) -- (0.657,0.000) -- cycle;\filldraw[draw=mtongyi,fill=mtongyi,line width=0.6pt] (0.124,0.082) -- (0.193,0.000) -- (0.124,-0.082) -- (0.054,0.000) -- cycle;\node[note,anchor=west,text=figink] at (0.837,0) {4.8$\times$};} & 1.98 & 0.41 & 0.041\,{\scriptsize[0.025, 0.060]} & 15.1\% \\
  \bottomrule
\end{tabular*}%

\end{table}

\textbf{\emph{After an eviction, a prefill lets the agent continue up to 12.7 times sooner.}}
For gpt-oss on BrowseComp-Plus, the first token arrives after 1.11\,s with the prefill and after 14.06\,s with the exact restore. The prefill is faster for every model and benchmark. The gain is smallest for Qwen3 on SWE-bench Verified, with a factor of 1.2, where old tool responses hold only 12.0\% of the context. Across the models and benchmarks, the factor grows with the share $\pi$ of old tool responses in Table~\ref{tab:workloads}: the more of the context they hold, the more time a prefill saves. This saving has a price in the next action, which the restore error $\varepsilon$ measures.

\textbf{\emph{The prefill changes the next action about as much as the drop itself.}}
For gpt-oss on BrowseComp-Plus, where the prefill saves the most time, the restore error $\varepsilon$ is 0.014, which is 10.9\% of the distance of \NoHistory{}. The drop itself costs 10.7\%, as the first experiment shows. The restore error is more than the cache part of 0.004 in the previous experiment, because it is the distance between the two caches themselves, and two caches can be equally far from \Full{} and still lead to different actions. A larger saving does not come with a larger restore error: Tongyi on the same benchmark saves less time and has the largest restore error, 0.041. For models such as the three we measure, a server can thus restore an evicted cache with a prefill. The agent waits less, and its next action changes about as much as the drop had already changed it.
\section{Conclusion}
We introduced a method that replays single LLM calls with different cache contents and measures how the agent's next action changes, and applied it to gpt-oss, Qwen3, and Tongyi on SWE-bench Verified and BrowseComp-Plus. With up to 81.4\% of the context dropped from the cache, the next action changes at least 83.7\% less than when the whole history is lost. Most of this comes from the text of the agent's own messages, and a detail that the agent has not written down is lost with the drop. After an eviction, a prefill reduces the TTFT by a factor of up to 12.7. Compared with an exact restore, it changes the next action at least 84.9\% less than when the whole history is lost. For models similar to these three, this indicates that a serving system can drop old tool responses from the cache, keep the agent's own messages, and restore an evicted cache with a prefill. More generally, our method can measure how the next action changes for other models and cache policies before they are deployed.

\paragraph{Limitations and future work.}
We compare single actions and do not measure whether the agent solves its task. We use 25 tasks per benchmark and three models with 21B to 30.5B parameters in one serving system, and the results may differ for other tasks, models, and systems. Qwen3 has only 5 measured steps on BrowseComp-Plus. Its results therefore rest on SWE-bench Verified, and we cannot compare it with Tongyi on search. A natural next step is to drop tool responses throughout a task and let the agent continue to the end, which would show whether small changes in single actions add up.

\subsection*{Author Statements}

\paragraph{Contributions.}
All authors developed the research questions and wrote the paper. Arya Raeesi implemented the code and ran the experiments.

\paragraph{Use of AI tools.}
We used generative AI tools to search for related work, to write and debug code, to draft and edit the text, and to draw the figures. We have reviewed all AI-assisted work and take responsibility for the final content of this work.

\bibliographystyle{ACM-Reference-Format}
\bibliography{references}

\appendix
\section{Additional Results}
\label{app:ablations}

\subsection{Which Old Tool Responses Does the Next Action Need?}
\label{sec:depth}

\begin{figure}[t]
  \centering
  \input{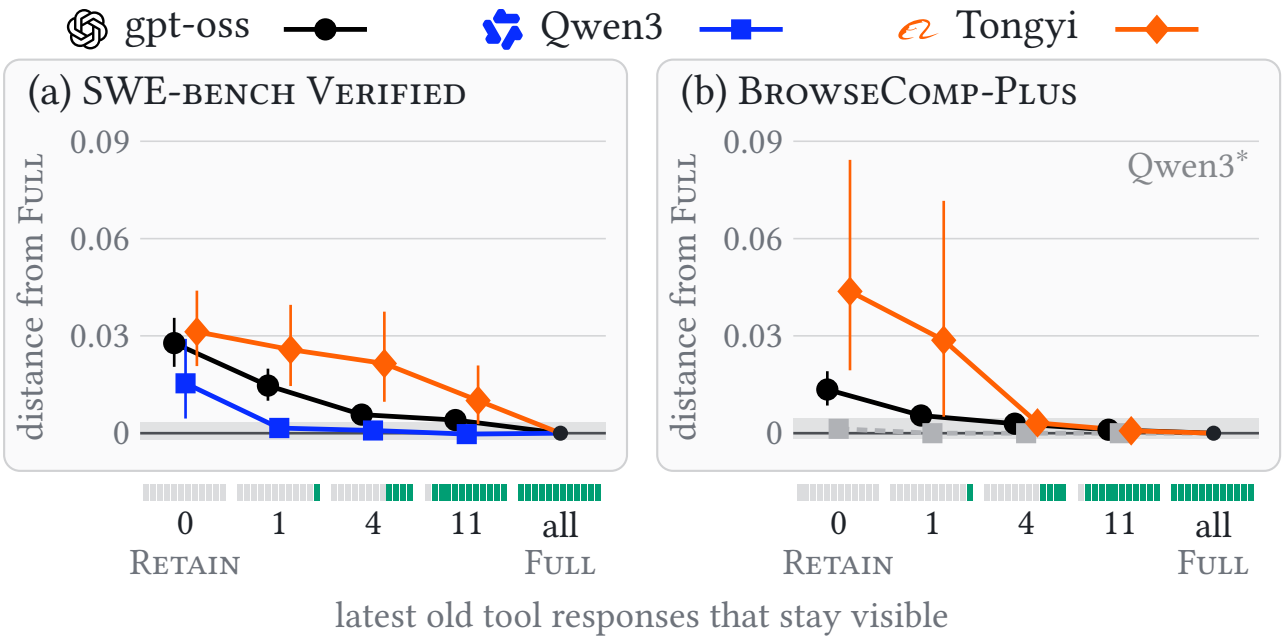}
  \caption{Distance from \Full{} (Equation~\ref{eq:distance}) when the latest $k$ old tool responses stay visible, from \Retain{} ($k = 0$) to \Full{}. Each marker is the mean over all measured steps (Equation~\ref{eq:mean}), and each vertical line is its 95\% confidence interval (Equation~\ref{eq:interval}). The strip below each $k$ shows the visible responses in green. The gray band is the confidence interval of the distance between two samples of \Full{} (Equation~\ref{eq:identity}). $^\ast$\,Qwen3 on BrowseComp-Plus has 5 measured steps.}
  \Description{Two panels, one per benchmark. The vertical axis is the distance from Full, from 0 to 0.09. The horizontal axis is the number of latest old tool responses that stay visible: 0, which is Retain, then 1, 4, 11, and all, which is Full. A strip below each number shows the visible responses in green and the dropped ones in gray. One line per model, in its color and marker shape, falls to zero at all, with a vertical line at each marker for its confidence interval. A gray band around zero is the distance between two samples of Full. The values at 0, 1, 4, and 11: SWE-bench Verified: gpt-oss 0.028, 0.015, 0.006, 0.004, Qwen3 0.015, 0.002, 0.001, 0.000, Tongyi 0.031, 0.026, 0.021, 0.010. BrowseComp-Plus: gpt-oss 0.013, 0.005, 0.003, 0.001, Qwen3 0.001, 0.000, 0.000, 0.000, Tongyi 0.044, 0.029, 0.003, 0.001. The line of Qwen3 on BrowseComp-Plus is gray and dashed and marked with an asterisk, because it has 5 measured steps.}
  \label{fig:depth}
\end{figure}

The experiments in Section~\ref{sec:results} drop all old tool responses at once, and two ablations change this. The first keeps the latest $k$ old tool responses visible, and Figure~\ref{fig:depth} gives the distance from \Full{} for $k = 1$, 4, and 11. The second drops the responses one by one during the task, and Table~\ref{tab:one-by-one} compares it with a single drop.

\textbf{\emph{The few latest tool responses account for most of what a drop costs.}}
For gpt-oss on BrowseComp-Plus, the latest old tool response holds 6.3\% of the tokens in old tool responses, and keeping it visible removes 59.2\% of the distance under \Retain{} (Equation~\ref{eq:shares}). The latest four hold 23.6\% of these tokens and remove 77.9\%. The latest four also remove 79.4\% for gpt-oss on SWE-bench Verified and 92.7\% for Tongyi on BrowseComp-Plus. Tongyi on SWE-bench Verified is the exception, where they remove 31.3\%. Its trajectories are the longest, and the latest 11 responses hold only 25.5\% of the tokens in its old tool responses. This is consistent with an agent that still uses early responses late in a task. For models similar to the three we measure, a server can therefore keep a few recent tool responses visible and drop the older ones at a lower cost.

\begin{table}[H]
  \centering
  \small
  \setlength{\tabcolsep}{3pt}
  \caption{Distance from \Full{} (Equation~\ref{eq:mean}) when old tool responses are dropped one by one or at once, with 95\% confidence intervals (Equation~\ref{eq:interval}). In both cases, the latest 11 old tool responses stay visible. The table includes only the steps where the two caches differ, and omits Qwen3, which has 4 such steps. $\downarrow$ marks columns where a lower value is closer to \Full{}.}
  \label{tab:one-by-one}
\begin{tabular*}{\columnwidth}{@{\extracolsep{\fill}}lrll@{}}
  \toprule
  Model & Steps & One by one\,$\downarrow$ & At once\,$\downarrow$ \\
  \midrule
  \multicolumn{4}{@{}l}{\emph{SWE-bench Verified}} \\
  \model{openai}{gpt-oss} & 131 & 0.005\,{\scriptsize[0.001, 0.008]} & 0.008\,{\scriptsize[0.004, 0.012]} \\
  \model{alibaba}{Tongyi} & 157 & 0.004\,{\scriptsize[0.000, 0.009]} & 0.015\,{\scriptsize[0.005, 0.031]} \\
  \addlinespace[2pt]
  \multicolumn{4}{@{}l}{\emph{BrowseComp-Plus}} \\
  \model{openai}{gpt-oss} & 141 & 0.003\,{\scriptsize[0.000, 0.007]} & 0.002\,{\scriptsize[$-$0.001, 0.005]} \\
  \model{alibaba}{Tongyi} & 35 & 0.003\,{\scriptsize[$-$0.003, 0.010]} & 0.004\,{\scriptsize[$-$0.002, 0.011]} \\
  \bottomrule
\end{tabular*}%

\end{table}

\textbf{\emph{Dropping the responses one by one costs about as much as dropping them at once.}}
A server can keep the latest 12 tool responses, including the newest one, and drop the oldest whenever a new one arrives, as the policy of~\cite{fu2026cache} does. The messages that the agent writes afterwards are then processed without the dropped response. For gpt-oss on BrowseComp-Plus, the next action is then 0.003 from \Full{}, and 0.002 after a single drop that leaves the same responses visible. The two intervals overlap for every model and benchmark. The difference is largest for Tongyi on SWE-bench Verified, where dropping one by one gives 0.004 and a single drop 0.015. We test this only with the latest 11 old tool responses visible. A server that keeps these can thus drop the older ones while the agent works.

\subsection{Does the Retained Cache Help with Dropped Details?}
\label{sec:details}

Section~\ref{sec:skip} tests a dropped detail directly, with a code that only an old tool response contains. We ask the same of the measured steps. If the cache of the agent's messages carried details of the old tool responses, \Retain{} would gain the most over \Recompute{} at steps whose action uses such a detail. We therefore separate the steps whose recorded action contains a word that occurs in an old tool response and nowhere in the visible tokens, as Appendix~\ref{app:setup} specifies. Table~\ref{tab:details} compares these steps with all others.

\begin{table}[H]
  \centering
  \small
  \setlength{\tabcolsep}{3pt}
  \caption{Steps whose action uses a detail that only old tool responses contain, and all other steps. The columns give the distance from \Full{} under \Retain{} (Equation~\ref{eq:mean}) and the cache part $\Dcache$ (Equation~\ref{eq:cache}), with 95\% confidence intervals (Equation~\ref{eq:interval}). $\downarrow$ marks the column where a lower value is closer to \Full{}. Benchmarks and models with fewer than 10 such steps are omitted.}
  \label{tab:details}
\begin{tabular*}{\columnwidth}{@{\extracolsep{\fill}}lrll@{}}
  \toprule
  Detail & Steps & $d_{\Retain,\Full}$\,$\downarrow$ & $\Dcache$ \\
  \midrule
  \multicolumn{4}{@{}l}{\model{openai}{gpt-oss}, \emph{SWE-bench Verified}} \\
  \quad only in old & 36 & 0.052\,{\scriptsize[0.032, 0.069]} & $-$0.009\,{\scriptsize[$-$0.020, 0.001]} \\
  \quad also visible & 210 & 0.024\,{\scriptsize[0.018, 0.030]} & 0.050\,{\scriptsize[0.032, 0.072]} \\
  \addlinespace[2pt]
  \multicolumn{4}{@{}l}{\model{alibaba}{Tongyi}, \emph{SWE-bench Verified}} \\
  \quad only in old & 14 & 0.017\,{\scriptsize[0.006, 0.029]} & $-$0.003\,{\scriptsize[$-$0.017, 0.013]} \\
  \quad also visible & 223 & 0.032\,{\scriptsize[0.021, 0.045]} & 0.011\,{\scriptsize[$-$0.003, 0.026]} \\
  \addlinespace[2pt]
  \multicolumn{4}{@{}l}{\model{openai}{gpt-oss}, \emph{BrowseComp-Plus}} \\
  \quad only in old & 29 & 0.014\,{\scriptsize[0.006, 0.024]} & 0.009\,{\scriptsize[$-$0.002, 0.020]} \\
  \quad also visible & 218 & 0.013\,{\scriptsize[0.008, 0.019]} & 0.022\,{\scriptsize[0.013, 0.032]} \\
  \bottomrule
\end{tabular*}%

\end{table}

\textbf{\emph{The retained cache brings no measurable gain where the action uses a dropped detail.}}
At these steps, the cache part of gpt-oss on BrowseComp-Plus is 0.009, and its interval includes zero. The same holds for the other two rows of this kind in Table~\ref{tab:details}. These rows contain 14 to 36 steps, and a small gain could therefore remain undetected. For gpt-oss, the cache part is larger at all other steps, which Section~\ref{sec:skip} traces to the positions of the tokens. In short, we find no sign that the agent recovers a dropped detail from the cache of its messages.

\subsection{How Much Memory Does a Drop Free?}
\label{app:cost}

A drop frees the cache of the old tool responses, whether the rest of the cache is retained or recomputed. The two differ in what the server reads again. Table~\ref{tab:cost} gives both, as medians over the steps that Section~\ref{sec:prefill} times.

\begin{table}[H]
  \centering
  \small
  \setlength{\tabcolsep}{3pt}
  \caption{The memory that a drop frees, and the tokens that the server reads again. The bar and the first columns give the size of the cache (Equation~\ref{eq:sizes}) and the share of it that a drop frees (Equation~\ref{eq:freed}). The freed part is the cache of the old tool responses (green). The last columns give the tokens that each condition reads again. Values are medians over the timed steps. $\uparrow$ and $\downarrow$ mark columns where a higher or a lower value is cheaper. $^\ast$\,Qwen3 on BrowseComp-Plus has 5 measured steps.}
  \label{tab:cost}
\begin{tabular*}{\columnwidth}{@{\extracolsep{\fill}}llrrrr@{}}
  \toprule
   & \multicolumn{3}{c}{Cache} & \multicolumn{2}{c}{Tokens read again\,$\downarrow$} \\
  \cmidrule(lr){2-4}\cmidrule(l){5-6}
  Model & \cachekey & GB & freed\,$\uparrow$ & \Recompute{} & \Retain{} \\
  \midrule
  \multicolumn{6}{@{}l}{\emph{SWE-bench Verified}} \\
  \model{openai}{gpt-oss} & \tikz[baseline=-0.6ex]{\fill[mgpt] (0,-0.075) rectangle (0.077,0.075);\fill[figold] (0.077,-0.075) rectangle (0.200,0.075);\path (0,0) -- (1.70,0);} & 0.36 & 61.7\% & 5,518 & 0 \\
  \model{qwen}{Qwen3} & \tikz[baseline=-0.6ex]{\fill[mqwen] (0,-0.075) rectangle (0.453,0.075);\fill[figold] (0.453,-0.075) rectangle (0.474,0.075);\path (0,0) -- (1.70,0);} & 0.86 & 4.4\% & 8,361 & 0 \\
  \model{alibaba}{Tongyi} & \tikz[baseline=-0.6ex]{\fill[mtongyi] (0,-0.075) rectangle (1.182,0.075);\fill[figold] (1.182,-0.075) rectangle (1.700,0.075);\path (0,0) -- (1.70,0);} & 3.08 & 30.5\% & 21,806 & 0 \\
  \addlinespace[2pt]
  \multicolumn{6}{@{}l}{\emph{BrowseComp-Plus}} \\
  \model{openai}{gpt-oss} & \tikz[baseline=-0.6ex]{\fill[mgpt] (0,-0.075) rectangle (0.138,0.075);\fill[figold] (0.138,-0.075) rectangle (0.772,0.075);\path (0,0) -- (1.70,0);} & 1.40 & 82.2\% & 10,022 & 0 \\
  \model{qwen}{Qwen3} & \tikz[baseline=-0.6ex]{\fill[figgray] (0,-0.075) rectangle (0.432,0.075);\fill[figold] (0.432,-0.075) rectangle (0.590,0.075);\path (0,0) -- (1.70,0);} & 1.07 & 26.9\%\rlap{\,$^\ast$} & 7,962 & 0 \\
  \model{alibaba}{Tongyi} & \tikz[baseline=-0.6ex]{\fill[mtongyi] (0,-0.075) rectangle (0.391,0.075);\fill[figold] (0.391,-0.075) rectangle (1.466,0.075);\path (0,0) -- (1.70,0);} & 2.66 & 73.3\% & 7,222 & 0 \\
  \bottomrule
\end{tabular*}%

\end{table}

\textbf{\emph{A drop frees up to 82.2\% of the cache, and only recomputation reads tokens again.}}
For gpt-oss on BrowseComp-Plus, the cache holds 1.40\,GB, and a drop frees 82.2\% of it. The freed share counts bytes at the timed steps, whereas the share $\pi$ in Table~\ref{tab:workloads} counts tokens at all measured steps, and the two therefore differ slightly. After the drop, \Recompute{} reads the 10,022 visible tokens again, whereas \Retain{} reads none. A server that retains the cache thus frees the same memory without any recomputation.

\section{Configuration}
\label{app:setup}

\newcommand{\group}[1]{\par\addvspace{0.6\baselineskip}\noindent\textbf{#1}\par\nobreak}
\newcommand{\setting}[2]{\par\noindent\hangindent=1em\hangafter=1\emph{#1:} #2\par}

This appendix lists the settings of all runs and the checks of the measurement. Where a setting differs between the models, the values are in the order gpt-oss, Qwen3, Tongyi.

\group{Shared.}
\setting{Benchmarks}{SWE-bench Verified, BrowseComp-Plus}
\setting{Tasks per benchmark}{25, drawn at random, the same for all models}
\setting{Measured steps per trajectory}{up to 10, drawn at random from the steps with an old tool response}
\setting{Outputs per step and condition}{16}
\setting{Maximum output length}{10,000 tokens}
\setting{Context limit}{131,072 tokens}
\setting{Seed}{0}

\group{Models.}
\setting{Checkpoints}{\texttt{openai/gpt-oss-20b}, \newline \texttt{Qwen/Qwen3-30B-A3B-Thinking-2507}, \newline \texttt{Alibaba-NLP/Tongyi-DeepResearch-30B-A3B}}
\setting{Parameters, total / active}{21B / 3.6B, 30.5B / 3.3B, 30.5B / 3.3B}
\setting{Layers}{24, 48, 48}
\setting{Weights}{MXFP4, BF16, BF16}
\setting{Temperature}{1.0, 0.6, 0.85}
\setting{Top-$p$}{1.0, 0.95, 0.95}
\setting{Exception on BrowseComp-Plus}{temperature 0.7 and top-$p$ 0.8 for Qwen3 and Tongyi, set by the agent of the benchmark}
\setting{Top-$k$}{none, 20, none}
\setting{Presence penalty}{none, none, 1.1}
\setting{Source of the sampling settings}{the defaults published with each model, and neutral values where a model has none}

\group{Agents.}
\setting{SWE-bench Verified}{mini-swe-agent 3.1.0~\cite{yang2024sweagent}, which shortens shell outputs of 10,000 characters or more}
\setting{BrowseComp-Plus}{the agents of the benchmark: one for gpt-oss, and one for Qwen3 that we also use for Tongyi}
\setting{Model calls per task on BrowseComp-Plus}{at most 20 for Qwen3 and Tongyi, the limit of the Qwen3 agent; 11 of the 25 Tongyi trajectories reach it and end without an answer}
\setting{Search tool}{BM25~\cite{robertson2009bm25}, five documents per search, each cut to 512 tokens}
\setting{Earlier reasoning}{kept in the context}
\setting{Context compaction}{none}

\group{Serving.}
\setting{Recording}{vLLM 0.35.0}
\setting{Replay}{AKV, with a faster GPU kernel for the experts of gpt-oss (log probabilities unchanged) and without the eviction that reclaims the memory of dropped tokens}
\setting{GPUs}{NVIDIA A100 (80\,GB): 1, 2, 2}

\group{Distance.}
\setting{Words of an action}{sequences of letters and digits, in lower case, from the arguments of the tool call or from the final answer}
\setting{Tool call against final answer}{similarity 0}
\setting{Name of the tool}{ignored, because gpt-oss sometimes appends other text to it}
\setting{Outputs without a valid action}{similarity 1 to each other and 0 to all other actions}
\setting{Further similarities (1 or 0)}{same name and arguments; same tool or, for a shell, same program}
\setting{Choice of the main similarity}{on a pilot with gpt-oss, before any conditions were compared}

\group{Checks.}
\setting{Identity}{\Full{} measured a second time, as an ordinary request without drops}
\setting{Positions}{\Recompute{} repeated with contiguous token positions, which is \Prefill{} (Section~\ref{sec:restore})}
\setting{Known tasks}{the agent must submit a code that it has read in an old tool response and has not written down; 400 outputs per condition}
\setting{Example in Figure~\ref{fig:conditions}}{a step of gpt-oss from a test run, not one of the measured steps}

\group{Additional results (Appendix~\ref{app:ablations}).}
\setting{Detail criterion (Appendix~\ref{sec:details})}{words of at least three characters, fixed before any results}
\setting{Visible old tool responses $k$}{1, 4, 11; with the newest one, $k = 11$ gives the latest 12 tool responses that the policy of~\cite{fu2026cache} keeps; several responses to the same step count as one}

\group{Latency.}
\setting{Timed steps}{up to 30 per benchmark and model, spread evenly over the context lengths}
\setting{Requests per step}{5 per case, on an empty cache}
\section{Computed Quantities}
\label{app:quantities}

This appendix defines the quantities that Section~\ref{sec:results} reports.

\paragraph{Distance as an estimate.}
The actions that we sample at a step are draws from a distribution, and the distance in Equation~\ref{eq:distance} is therefore an estimate. Let $p_c(\cdot \mid t)$ be the distribution of the next action at step $t$ under condition $c$, as in Figure~\ref{fig:conditions}. The quantity that Equation~\ref{eq:distance} estimates is
\begin{equation}
  D_{c,c'}(t) = \tfrac{1}{2} \, \mathbb{E}\bigl[ s(a, \tilde{a}) \bigr] + \tfrac{1}{2} \, \mathbb{E}\bigl[ s(a', \tilde{a}') \bigr] - \mathbb{E}\bigl[ s(a, a') \bigr] ,
  \label{eq:true-distance}
\end{equation}
where $a, \tilde{a} \sim p_c(\cdot \mid t)$ and $a', \tilde{a}' \sim p_{c'}(\cdot \mid t)$ are independent. It is half the squared maximum mean discrepancy between the two distributions, with the similarity $s$ as the kernel~\cite{gretton2012kernel}. Since $s$ is positive definite~\cite{bouchard2013jaccard}, $D_{c,c'}(t)$ is never negative, and it is 0 if both conditions lead to the same actions equally often.

The estimate is unbiased. Equation~\ref{eq:similarity} leaves out the pairs with $i = j$, which within one condition would compare an action with itself and add a similarity of 1. All remaining pairs consist of two independent draws, which gives
\begin{equation}
  \mathbb{E}\bigl[ d_{c,c'}(t) \bigr] = D_{c,c'}(t) .
  \label{eq:unbiased}
\end{equation}
An unbiased estimate of a quantity that is close to 0 lies below 0 in some samples. A distance, a part, or a restore error can therefore be slightly negative, and a share can exceed 100\%.

\paragraph{Means over steps.}
With $B = 16$ actions per condition, the distance at a single step is a noisy estimate, and we interpret only means over steps. Let $\cT_j$ be the measured steps of trajectory $j$, with $\cT = \cT_1 \cup \dots \cup \cT_J$. The reported distance from \Full{}, and its value for trajectory $j$, which is a small dot in Figure~\ref{fig:drop}, are
\begin{align}
  d_{c,\Full} &= \frac{1}{|\cT|} \sum_{t \in \cT} d_{c,\Full}(t) , \notag \\
  d_{c,\Full}^{\,j} &= \frac{1}{|\cT_j|} \sum_{t \in \cT_j} d_{c,\Full}(t) . \label{eq:mean}
\end{align}
Every measured step has the same weight. The parts in Equation~\ref{eq:parts} and the restore error in Equation~\ref{eq:restore} are means of the same form, and we write $\Delta_x$ for the mean of a part $x$.

\paragraph{Shares.}
A distance has no unit, and its size depends on how much the actions of a model vary. We therefore also report distances as shares of $d_{\NoHistory,\Full}$, the distance of an agent that has lost its whole history:
\begin{subequations}
\label{eq:shares}
\begin{align}
  & 1 - \frac{d_{\Retain,\Full}}{d_{\NoHistory,\Full}} && \text{recovered by \Retain{},} \\[3pt]
  & \frac{\Delta_x}{d_{\NoHistory,\Full}} && \text{share of a part $x$,} \\[3pt]
  & \frac{\varepsilon}{d_{\NoHistory,\Full}} && \text{share of the restore error,} \\[3pt]
  & 1 - \frac{d_{k,\Full}}{d_{\Retain,\Full}} && \text{removed by keeping $k$,}
\end{align}
\end{subequations}
where $d_{k,\Full}$ is the distance from \Full{} when the latest $k$ old tool responses stay visible. The last share is relative to $d_{\Retain,\Full}$, the distance that a drop of all old tool responses causes. Each share is a ratio of two means over steps. We do not average the ratios of single steps, because such a ratio is unstable when its denominator is close to 0. Since the parts add up to $d_{\NoHistory,\Full}$, the share that \Retain{} recovers is the sum of the shares of the text part and the cache part.

\paragraph{TTFT}
The TTFT of a restore is the time from sending a request on an empty cache until its first token arrives. Let $\cT'$ be the timed steps and $r$ a restore, exact or prefill. We repeat every request five times, and repetition $i$ is sent at $u_{r,i}(t)$ and answered with one token at $v_{r,i}(t)$. The TTFT of a step, the reported TTFT, and the factor in Table~\ref{tab:restore} are
\begin{align}
  \tau_r(t) &= \operatorname*{median}_{i = 1, \dots, 5} \bigl( v_{r,i}(t) - u_{r,i}(t) \bigr) , \label{eq:ttft} \\
  T_r &= \operatorname*{median}_{t \in \cT'} \tau_r(t) , \label{eq:time} \\
  \text{factor} &= T_{\text{exact}} / T_{\text{prefill}} . \label{eq:factor}
\end{align}
We use medians, which a single slow request does not change.

\paragraph{Cache size.}
We compute the size of a cache from the configuration of the model. We do not measure it, because the replay runs without the eviction that reclaims the memory of dropped tokens, as Appendix~\ref{app:setup} lists. A layer stores one key and one value per token, for $h$ key-value heads of dimension $e$ and $w$ bytes per number, which gives $b$ bytes per token and layer. With $L_{\text{all}}$ layers that attend to all tokens and $L_{\text{win}}$ layers that attend only to the latest 128, a cache of $n$ tokens has the size
\begin{align}
  b &= 2 h e w , \label{eq:bytes} \\
  M(n) &= b \bigl( L_{\text{all}}\, n + L_{\text{win}} \min(n, 128) \bigr) . \label{eq:size}
\end{align}
All three models have $b = 2{,}048$ bytes. Qwen3 and Tongyi have $L_{\text{all}} = 48$ and $L_{\text{win}} = 0$, and gpt-oss has $L_{\text{all}} = L_{\text{win}} = 12$. Equation~\ref{eq:size} assumes that a server stores no more than the latest 128 tokens in the layers of the second group. The sizes and the freed share in Table~\ref{tab:cost} are medians over the timed steps,
\begin{align}
  M_{\text{with}} &= \operatorname*{median}_{t \in \cT'} M(n_t) , \notag \\
  M_{\text{without}} &= \operatorname*{median}_{t \in \cT'} M\bigl(n_t - |\cO_t|\bigr) , \label{eq:sizes} \\
  \text{freed} &= 1 - M_{\text{without}} / M_{\text{with}} . \label{eq:freed}
\end{align}

\section{Statistics}
\label{app:statistics}

Every interval in this paper is the 95\% percentile interval of a bootstrap that resamples whole trajectories.

\paragraph{Why whole trajectories.}
The steps of one trajectory share a task and a history, and their distances are therefore not independent. An interval that treated the steps as independent would be too narrow. Different trajectories come from different tasks, and we therefore resample trajectories and keep the steps of each one together~\cite{cameron2015cluster}.

\paragraph{Resamples.}
Let $J$ be the number of trajectories with measured steps, and $\cT_j$ the measured steps of trajectory $j$, as in Equation~\ref{eq:mean}. For resample $r = 1, \dots, R$ with $R = 10{,}000$, we draw the trajectories $j_1^{(r)}, \dots, j_J^{(r)}$ independently and uniformly from $\{1, \dots, J\}$. A trajectory can therefore occur several times in a resample, or not at all. The distance of the resample is the mean over the steps of the drawn trajectories,
\begin{equation}
  d_{c,\Full}^{\,(r)} = \frac{\sum_{i=1}^{J} \sum_{t \in \cT_{j_i^{(r)}}} d_{c,\Full}(t)}{\sum_{i=1}^{J} \bigl| \cT_{j_i^{(r)}} \bigr|} .
  \label{eq:resample}
\end{equation}
Every other quantity $\theta$ of Appendix~\ref{app:quantities} is a function of such means, and $\theta^{(r)}$ is the same function of the means of resample $r$. For a share, the numerator and the denominator thus come from the same resample. This gives the values $\theta^{(1)}, \dots, \theta^{(R)}$.

\paragraph{Confidence interval.}
Let $\theta_{(1)} \le \dots \le \theta_{(R)}$ be these values in increasing order. Their $\alpha$-quantile lies between two neighboring values,
\begin{align}
  Q_\alpha &= \theta_{(k)} + \gamma \bigl( \theta_{(k+1)} - \theta_{(k)} \bigr) , \label{eq:quantile} \\
  k &= \lfloor (R - 1) \alpha \rfloor + 1 , \qquad
  \gamma = (R - 1) \alpha - (k - 1) . \notag
\end{align}
The 95\% confidence interval contains the middle 95\% of the resampled values,
\begin{equation}
  \mathrm{CI}(\theta) = \bigl[\, Q_{0.025},\; Q_{0.975} \,\bigr] .
  \label{eq:interval}
\end{equation}
For $R = 10{,}000$, $Q_{0.025}$ lies between the 250th and the 251st smallest value, and $Q_{0.975}$ between the 9,750th and the 9,751st. This is the percentile interval of the bootstrap~\cite{hesterberg2014bootstrap}. It does not assume that $\theta$ is normally distributed, and it is in general not symmetric around the estimate, which is why we report both of its ends. We say that $\theta$ excludes zero if $0 \notin \mathrm{CI}(\theta)$.

\paragraph{Scope of the intervals.}
An interval describes the variation between trajectories, and it is reliable only if the trajectories are many enough to represent the tasks of a benchmark. The number of trajectories $J$ can be smaller than the 25 tasks in Table~\ref{tab:workloads}, because a trajectory without old tool responses has no measured step. We report no $p$-values and do not adjust the intervals for the number of benchmarks and models. Among several intervals, one can exclude zero by chance. The times and sizes in Equations~\ref{eq:time} and~\ref{eq:sizes} are medians without intervals.

\paragraph{Identity check.}
The identity check measures the distance that sampling alone produces. Let \Full{}$'$ be a second set of $B$ actions under \Full{}, which we obtain from an ordinary request without any drop. Both sets are drawn from the same distribution, and by Equation~\ref{eq:true-distance} their distance is 0 in expectation,
\begin{align}
  d_{\Full',\Full} &= \frac{1}{|\cT|} \sum_{t \in \cT} d_{\Full',\Full}(t) , \notag \\
  \mathbb{E}\bigl[ d_{\Full',\Full}(t) \bigr] &= 0 . \label{eq:identity}
\end{align}
The gray band in Figures~\ref{fig:skip} and~\ref{fig:depth} is $\mathrm{CI}(d_{\Full',\Full})$. A distance inside this band cannot be told apart from the distance between two samples of the same condition. The check also covers the replay itself, because a band away from 0 would show that the replay changes the actions even when nothing is dropped.

\end{document}